\documentclass[a4paper,11pt]{article}
\pdfoutput=1

\usepackage{float}
\usepackage{jcappub}

\usepackage[T1]{fontenc}
\usepackage{color}
\usepackage{booktabs}
\usepackage{array}
\usepackage[normalem]{ulem}
\usepackage{xcolor}
\usepackage{amssymb}
\DeclareUnicodeCharacter{03B1}{\ensuremath{\alpha}}

\usepackage[a4paper,left=24mm,right=24mm,top=22mm,bottom=24mm,footskip=11mm]{geometry}
\AtBeginDocument{%
  \setlength{\abovedisplayskip}{7pt plus 2pt minus 2pt}%
  \setlength{\belowdisplayskip}{7pt plus 2pt minus 2pt}%
  \setlength{\abovedisplayshortskip}{3pt plus 1pt}%
  \setlength{\belowdisplayshortskip}{5pt plus 1pt minus 1pt}%
}

\usepackage{blindtext}
\usepackage{enumitem}
\usepackage{xcolor}
\usepackage{empheq}
\usepackage{soul}
\usepackage{xcolor}
\usepackage{tikz}
\usepackage{hyperref}
\usepackage{pgffor}
\allowdisplaybreaks

\newsavebox{\benchmarkplotbox}
\newcommand{\benchmarkplot}[2]{%
  \sbox{\benchmarkplotbox}{\includegraphics[width=0.467\columnwidth,trim=16bp 0 0 0,clip]{#2}}%
  \makebox[0.023\columnwidth][c]{\raisebox{0.54\ht\benchmarkplotbox}[0pt][0pt]{%
    \rotatebox[origin=c]{90}{\small $P_{#1}(k,\eta_{\rm reh})/(\pi H_I^4)$}}}%
  \usebox{\benchmarkplotbox}%
}

\definecolor{lime}{HTML}{A6CE39}
\DeclareRobustCommand{\orcidicon}{
	\begin{tikzpicture}
	\draw[lime, fill=lime] (0,0)
	circle [radius=0.2]
	node[white] {{\fontfamily{qag}\selectfont \tiny ID}};
	\draw[white, fill=white] (-0.0625,0.095)
	circle [radius=0.007];
	\end{tikzpicture}
	\hspace{-2mm}
}

\foreach \x in {A, ..., Z}{\expandafter\xdef\csname orcid\x\endcsname{\noexpand\href{https://orcid.org/\csname orcidauthor\x\endcsname}
			{\noexpand\orcidicon}}
}

\title{\boldmath Primordial magnetic fields through the reheating conductivity gap}

\author[1,\ast]{Arko Bhaumik\orcidA{}}
\author[1,\dagger]{, Nilanjandev Bhaumik\orcidB{}}
\author[1,2,\ddagger]{, and Suddhasattwa Brahma\orcidC{}}

\affiliation[1]{Physics and Applied Mathematics Unit (PAMU),
Indian Statistical Institute,
203, B. T. Road, Kolkata  - 700 108, West Bengal, India}
\affiliation[2]{Higgs Centre for Theoretical Physics, School of Physics and Astronomy, University of Edinburgh,
Edinburgh EH9 3FD, U.K.}

\emailAdd{$^\ast$arkobhaumik12@gmail.com}
\emailAdd{$^\dagger$nilanjandevbhaumik@gmail.com}
\emailAdd{$^\ddagger$suddhasattwa.brahma@gmail.com}

\abstract{
The magnetic fields observed on cosmological scales, often explained with inflationary magnetogenesis mechanisms, are one of the most compelling avenues to probe the early universe. On the other hand, predicting observable quantities requires that we also take into account the post-inflationary evolution of the magnetic and electric fields generated during inflation. Working with simple Ratra-type models of magnetogenesis, we show that the uncertainty in the pre-BBN expansion and conductivity histories can shape observable primordial magnetic fields (PMFs) even on scales that later obey flux freezing. We perform exact mode-matching of the gauge field and its time derivative at the end of inflation, modeling the reheating stage with a constant effective equation of state and negligible conductivity. This reveals a scale-dependent redistribution of energy between the electric and magnetic sectors, governed by the non-conformal coupling. In the post-reheating radiation-dominated era, this modified spectrum survives via magnetic flux-freezing, substantially altering the late-time estimate of the observable PMF.
}

\begin{document}
\maketitle
\raggedbottom

\section{Introduction}
\label{sec:introduction}

\vspace{1mm}

Magnetic fields are observed in a wide variety of astrophysical environments, including galaxies, galaxy clusters, and the intergalactic medium. However, their origin remains one of the outstanding puzzles of modern cosmology. Presence of magnetic fields with coherence lengths far exceeding what can be explained by astrophysical dynamo amplification alone has been inferred from Faraday rotation measurements, synchrotron emission, and, more recently, from gamma-ray observations of blazars, which yield model-dependent lower bounds on intergalactic field  strengths~\cite{2010Sci...328...73N, 2011ApJ...727L...4D, Tiede:2017aql}. At a magnetic correlation length of $1\,\mathrm{Mpc}$, a recent conservative analysis estimated a lower bound of approximately $2\times10^{-17}\,\mathrm{G}$, assuming that source activity began at the start of the very high-energy observations~\cite{Blunier:2025ddu}. A joint Fermi-LAT and H.E.S.S. analysis reports $B>7.1\times10^{-16}\,\mathrm{G}$ for the same correlation length and a source duty cycle of $10\,\mathrm{yr}$~\cite{HESS:2023zwb}. Simultaneously, a typical indirect upper bound of $\mathcal{O}(\rm 10^{-9})\:\rm G$ is indicated by current cosmological datasets extending across the Cosmic Microwave Background (CMB)~\cite{Durrer:2006pc, 2010PhRvD..81d3517S, Kunze:2013uja, PlanckPMF2016,Zucca:2016iur, Jedamzik2020}, large-scale structure \cite{Kim:1994zh, Kahniashvili:2012dy, Kunze:2022mlr,Adi:2023doe, Ralegankar:2024arh}, and the 21 cm and Lyman-$\alpha$ windows \cite{Tashiro:2006uv,Schleicher:2008hc,Kunze:2018cnn,Minoda:2018gxj,Bera:2020jsg, Cruz:2023rmo,Bhaumik:2024efz, Pavicevic:2025gqi, Bhaumik:2026mlc}. These observations motivate the idea that a primordial magnetic field (PMF), generated in the very early universe and later amplified through compression and turbulence during the cosmic structure formation process~\cite{Vazza:2014jga, Dolag:1999wvi, Mtchedlidze:2021bfy}, may have important contributions in shaping the observable universe today~\cite{2012JCAP...11..055F, 2010MNRAS.403..453D, 2024A&A...690A..59S}. Since PMFs influence several cosmological observables, they would potentially provide a direct window into physical processes at energies far beyond those accessible in terrestrial experiments. For comprehensive reviews of PMFs, their generation mechanisms and their observational signatures, see Refs.~\cite{Kandus:2010nw, Durrer:2013pga, Subramanian:2015lua}.

The coherence length of the magnetic fields is limited by the horizon size at the time of field generation. Inflation offers a mechanism to generate and stretch magnetic correlations over cosmological distances. Standard Maxwell electrodynamics is conformally invariant in a four-dimensional Friedmann-Lema\^itre-Robertson-Walker (FLRW) background, and this conformal invariance forbids the amplification of vacuum fluctuations of gauge fields during inflation. Any successful model of inflationary magnetogenesis must therefore break this conformal symmetry. One of the simplest and most extensively studied possibilities is to introduce a time-dependent, non-minimal coupling between the field strength tensor and a function of the inflaton or of the scale factor, as originally proposed by Ratra ~\cite{Ratra:1991bn}. In such models, the time-dependent gauge-kinetic coupling breaks conformal invariance during inflation and permits the amplification of gauge-field vacuum fluctuations. We take the coupling to reach unity at the end of inflation and remain constant thereafter, restoring standard Maxwell electrodynamics. While functionally simple, this class of models already captures the essential physics of gauge-field amplification and provides an
analytically tractable setting in which to study the subsequent post-inflationary evolution of the generated electromagnetic fields. However, its phenomenological implications remain sensitive to the latter phase.

This sensitivity is physically important. Most treatments of inflationary magnetogenesis focus on the spectra generated during inflation itself, together with their behavior once the universe has settled into the standard hot Big Bang radiation-dominated (RD) era. In the latter regime, the presence of a highly conducting primordial plasma is well established: the primordial electric field (PEF) is efficiently damped on a timescale set by the inverse conductivity, while the magnetic flux becomes effectively frozen into the plasma and subsequently redshifts as ordinary radiation. Hence, such an extrapolation is justified only when the magnetic field evolves in the presence of a highly conductive medium. In general, however, the magnetic and electric sectors remain dynamically coupled as long as the conductivity of the ambient medium is negligible. In that regime, Faraday induction permits an exchange of energy between the two sectors. Therefore, even when the total electromagnetic energy density redshifts as $a^{-4}$, the PMF and PEF power spectra separately need not do so.

However, what is less commonly addressed is the intermediate stage between the end of inflation and the onset of  Big Bang Nucleosynthesis (BBN). Because BBN is highly sensitive to both the expansion rate and the composition of the relativistic plasma, the Universe must have entered an
approximately standard, thermalized radiation-dominated phase by temperatures of order a few MeV~\cite{Hannestad:2004px, Barbieri:2025moq}. But the post-inflationary history prior to the onset of BBN is not uniquely fixed by current observations. This lacuna is often filled by either modeling this phase with radiation domination throughout, or modeling it with a finite duration of a reheating phase followed by a radiation domination. In the first (somewhat idealized) scenario, the inflaton field(s) decay completely to standard model particles almost instantaneously just after inflation, and we can expect quite high conductivity from just after the end of inflation. On the other hand, in the second scenario, after the inflation ends, the universe is still dominated by the inflaton, which would then oscillate at the bottom of the potential well and decay slowly to standard model particles. In perturbative reheating, the inflaton decay width $\Gamma_\phi$ is set by its couplings to the daughter fields. When $\Gamma_\phi\ll H$, only a small fraction of the condensate energy is transferred per Hubble time; decay becomes efficient when $H$ falls to order $\Gamma_\phi$~\cite{Allahverdi:2010xz,Lozanov:2019jxc}. This criterion concerns energy transfer, not electrical conductivity. Charged decay products can carry a current before they dominate the energy density or reach thermal equilibrium. Thermalization proceeds through scattering and particle production~\cite{Davidson:2000er,Allahverdi:2000ss,Mukaida:2015ria}, and that leads to conducting plasma~\cite{Ahonen:1996nq,Baym:1997gq}.

We consider the limiting case in which the induced current is negligible for a finite interval after inflation, before the highly conducting radiation era begins. We set $\sigma=0$ during this interval to isolate the transfer of power between the electric and magnetic sectors~\cite{Kobayashi:2019uqs}.

The expansion during this interval need not be radiation-like. Rapid coherent oscillations of a scalar field about a quadratic minimum give a matter-like equation of state, $\langle w\rangle\simeq0$~\cite{Turner:1983he}. Kination, by contrast, is a phase in which scalar kinetic energy dominates over potential energy, giving $w\simeq1$~\cite{Spokoiny:1993kt,Pallis:2005bb}. A temporary era of primordial-black-hole domination is also matter-like and can end in radiation domination through Hawking evaporation~\cite{Hidalgo:2011fj,Inomata:2020lmk}.

During such a low-conductivity interval, the electromagnetic field no longer experiences the coupling function that amplified it during inflation, nor does it experience the strong damping and flux-freezing associated with a conducting medium. Instead, it evolves according to the source-free Maxwell equations in an expanding background. Crucially, this evolution mixes the magnetic and electric sectors: a mode function that was primarily ``magnetic'' or ``electric'' at the end of inflation can source both types of power at later times, with the precise mixing fixed by the relative phase between the mode function and its time derivative. Capturing this evolution requires retaining the relative phase between the gauge-field mode and its time derivative. Matching the mode and its derivative across the end of inflation preserves this information\footnote{For matching the gauge-field modes and their derivatives, see Ref.~\cite{Maity:2021qps}. For direct evolution of the electromagnetic power spectra using their inflationary values as initial data, see Refs.~\cite{Maiti:2024nhv,Maiti:2025cbi}. A similar perspective on induction of PMFs from stronger PEFs is discussed in Ref.~\cite{Kobayashi:2019uqs}.}, whereas specifying only the initial electric and magnetic power spectra does not. We therefore perform the matching at the level of the gauge-field modes, rather than relying on the two initial power spectra alone, to obtain a complete description of the subsequent electric--magnetic transfer (App.~\ref{sec:appA}).
In this work, we develop and apply exactly such a mode-matching framework\footnote{It is rather common in cosmology to find that mode-matching leads to important physical consequences in exxpanding backgrounds~\cite{Deruelle:1995kd, Lello:2013awa, Brahma:2013rua}.} to a simple Ratra-type inflationary magnetogenesis model, modeling the post-inflationary epoch as a barotropic fluid with constant effective equation-of-state parameter $w$ and zero conductivity, lasting for a finite number of $e$-foldings $N_{\rm reh}$ before the onset of standard radiation domination. By matching the gauge-field mode function and its first derivative at the end of inflation, we obtain exact, phase-sensitive expressions for the PMF and PEF power spectra at any subsequent time during this low-conductivity era. We show that these spectra are not simple redshifted copies of their inflationary counterparts; rather, they generically exhibit a redistribution of power between the magnetic and electric sectors, whose direction and magnitude depend sensitively on the non-conformal coupling index $n$ of the underlying magnetogenesis model. We characterize this redistribution analytically in both the subhorizon and superhorizon regimes at the end of reheating, verify our analytic results numerically and retain the phase-sensitive interference term in the post-inflationary spectra. As shown in App.~\ref{sec:appA}, this term depends on $\operatorname{Re}[A_k(\eta_I)A_k'(\eta_I)^*]$, which the two initial power spectra alone do not determine.

We then extend this treatment to the standard RD era, where a large conductivity is finally established. We demonstrate explicitly, at the level of the mode functions, how the electric field is exponentially damped while the magnetic spectrum becomes flux frozen, thereby preserving whatever modifications were imprinted during the earlier low-conductivity epoch. This allows us to connect our mode-matched, post-inflationary spectra directly to late-time estimates of the PMF strength on astrophysically relevant scales. We find that, for a range of magnetogenesis parameters, the duration and equation of state of the low-conductivity epoch can substantially enhance the late-time smoothed magnetic field amplitude relative to naive estimates based purely on inflationary spectra redshifted as radiation. We also discuss the important caveat that such enhancements occur precisely in parameter regions associated with potentially large electric-field backreaction during inflation, so that a fully consistent picture requires pairing our post-inflationary analysis with a
backreaction-safe inflationary magnetogenesis mechanism.

The remainder of this paper is organized as follows. In
Sec.~\ref{sec:inflationary_electrodynamics}, we review the non-conformal
Ratra-type model of inflationary electrodynamics and the resulting
inflationary mode function and power spectra. In Sec.~\ref{sec:modematch}, we develop the mode-matching framework for the low-conductivity post-inflationary era, derive the exact PMF and PEF power spectra at the end of reheating, and analyze their subhorizon and superhorizon asymptotics before comparing them to a full numerical evaluation. In Sec.~\ref{sec:postreh}, we extend the analysis into the RD era, demonstrating explicitly the damping of the electric spectrum and the flux-freezing of the magnetic spectrum in the presence of a large conductivity. In Sec.~\ref{sec:late_time_pmf}, we use these results to estimate the late-time PMF strength and quantify its enhancement relative to a naive redshift-only estimate. We conclude in Sec.~\ref{sec:discussion} with a summary of our results and a discussion of their implications for future model building and observational tests.

\section{Review of inflationary magnetogenesis with non-conformal action}
\label{sec:inflationary_electrodynamics}

In this section, we establish the inflationary magnetogenesis setup and fix
our conventions for the gauge-field mode functions and the electromagnetic
power spectra. We consider the simplest realization of conformal-symmetry
breaking, namely a time-dependent $U(1)$ gauge-kinetic coupling of the
Ratra type~\cite{Ratra:1991bn}. The model is used here primarily as a
well-defined inflationary initial condition for the subsequent post-inflationary evolution. The mode-matching formalism developed below is,
however, more general and can be applied to any magnetogenesis scenario for
which the gauge-field mode function and its first derivative are known at the
end of inflation, as shown in App~\ref{sec:appA}.

\subsection{Gauge-field action}

We work in a spatially flat FLRW spacetime,
\begin{equation}
    ds^2=a^2(\eta)\left(-d\eta^2+d\mathbf{x}^2\right)\:,
\end{equation}
where $\eta$ is conformal time and $a(\eta)$ is the scale factor. The
electromagnetic action is taken to be
\begin{equation}
    S_A=-\frac{1}{4}\int d^4x\,\sqrt{-g}\,
    f(\eta)F_{\mu\nu}F^{\mu\nu}\:,
    \label{eq:gauge_action}
\end{equation}
where $F_{\mu\nu}=\partial_\mu A_\nu-\partial_\nu A_\mu$ and $f(\eta)$ is a
dimensionless gauge-kinetic coupling. A time-dependent $f(\eta)$ explicitly
breaks the conformal invariance of the Maxwell action and thereby permits the
amplification of electromagnetic vacuum fluctuations during inflation.
\noindent We work in the Coulomb gauge,
\begin{equation}
    A_0=0,
    \qquad
    \partial_i A_i=0\:.
    \label{eq:coulomb_gauge}
\end{equation}
The action then reduces to
\begin{equation}
    S_A=\frac{1}{2}\int d\eta\,d^3x\,
    f(\eta)\left[
    A_i' A_i'
    -\frac{1}{2}
    \left(\partial_i A_j-\partial_j A_i\right)^2
    \right]\:,
    \label{eq:gauge_action_coulomb}
\end{equation}
where a prime denotes differentiation with respect to conformal time. The
function $f(\eta)$ controls both the departure from conformal invariance and
the effective gauge coupling. We assume that it evolves during inflation and
approaches unity at its end, so that standard Maxwell electrodynamics is restored subsequently.
\noindent For definiteness, we adopt the power-law profile \cite{Jain:2012vm},
\begin{equation}
    f(\eta)=f_I
    \left(\frac{\eta_I}{\eta}\right)^{2n}\:,
    \qquad
    f_I=1\:,
    \label{eq:f_profile}
\end{equation}
where $\eta_I<0$ denotes the conformal time at the end of inflation and $n$
is a constant parameter. The normalization $f_I=1$ makes $f$ continuous when it becomes constant at the transition to the post-inflationary epoch \cite{Jain:2012vm,Martin:2007ue,Demozzi:2009fu,Kanno:2009ei,Ferreira:2013sqa,Ferreira:2014hma}. The parameter $n$ determines the relative amplification of the magnetic and electric sectors during inflation.

\subsection{Quantization and mode equation}

The transverse gauge field can be expanded in terms of the two physical
polarization states as
\begin{equation}
    A_i(\mathbf{x},\eta)=
    \int\frac{d^3k}{(2\pi)^3}
    \sum_{s=\pm}
    \left[
    \epsilon_i^{(s)}(\mathbf{k})A_k(\eta)
    e^{-i\mathbf{k}\cdot\mathbf{x}}\hat c_{\mathbf{k},s}
    + \epsilon_i^{(s)*}(\mathbf{k})A_k^*(\eta)
    e^{i\mathbf{k}\cdot\mathbf{x}}\hat c^\dagger_{\mathbf{k},s}
    \right]\:.
    \label{eq:gauge_field_expansion}
\end{equation}
The creation and annihilation operators obey the canonical commutation relation
\begin{equation}
    [\hat c_{\mathbf{k},s},
    \hat c^\dagger_{\mathbf{k}',s'}]
    =
    (2\pi)^3 \; \delta_{ss'} \; \delta^{(3)}
    (\mathbf{k}-\mathbf{k}')\:.
    \label{eq:creation_annihilation}
\end{equation}

\noindent For the two transverse polarizations $s=\pm$, the polarization vectors satisfy transversality, orthonormality and completeness:
\begin{align}
    k_i\epsilon_i^{(s)}(\mathbf{k})&=0,
    \qquad
    \epsilon_i^{(s)}(\mathbf{k})
    \epsilon_i^{(s')*}(\mathbf{k})=\delta_{ss'},
    \label{eq:polarization_properties}\\*
    \sum_{s=\pm}
    \epsilon_i^{(s)}(\mathbf{k})
    \epsilon_j^{(s)*}(\mathbf{k})
    &=\delta_{ij}-\frac{k_i k_j}{k^2}.
    \label{eq:polarization_completeness}
\end{align}

\noindent The momentum conjugate to $A_i$ is $\Pi_i(\mathbf{x},\eta)=f(\eta)A_i'(\mathbf{x},\eta)$. Canonical quantization therefore fixes the mode normalization through the Wronskian condition,
\begin{equation}
    A_k A_k^{*\,\prime}-A_k' A_k^*
    =\frac{i}{f(\eta)}.
    \label{eq:wronskian}
\end{equation}
Varying the action~\eqref{eq:gauge_action_coulomb} gives the mode equation; for the power-law coupling~\eqref{eq:f_profile}, it takes the form shown in the second line:
\begin{align}
    A_k''+\frac{f'}{f}A_k'+k^2A_k&=0,
    \label{eq:general_mode_equation}\\
    A_k''-\frac{2n}{\eta}A_k'+k^2A_k&=0.
    \label{eq:ratra_mode_equation}
\end{align}

\noindent Since $A_k$ is not canonically normalized when $f$ is time-dependent, we introduce the canonical variable $v_k$, whose equation is
\begin{align}
    v_k&\equiv\sqrt{f}\,A_k,
    \label{eq:canonical_variable}\\
    v_k''+
    \left[k^2-\frac{(\sqrt{f})''}{\sqrt{f}}\right]v_k&=0.
    \label{eq:canonical_mode_equation}
\end{align}
The time dependence of the gauge-kinetic coupling thus acts as an effective pump field for the electromagnetic fluctuations.

\subsection{Inflationary solution}

We approximate the inflationary background as de Sitter to leading order, so
that
\begin{equation}
    a(\eta)=-\frac{1}{H_I\eta},
    \qquad
    \eta<\eta_I<0\:,
    \label{eq:de_sitter_background}
\end{equation}
where $H_I$ is the inflationary Hubble scale. Imposing the Bunch-Davies initial condition on subhorizon scales,
\begin{equation}
    v_k(\eta)\longrightarrow
    \frac{e^{-ik\eta}}{\sqrt{2k}}\:,
    \qquad \text{as} \:\:\;
    -k\eta\rightarrow\infty\:,
    \label{eq:BD_condition}
\end{equation}
the normalized solution of Eq.~\eqref{eq:ratra_mode_equation} can be written
as
\begin{equation}
    A_k(\eta) =
    \sqrt{-\dfrac{\pi\eta}{4f_I}}\; e^{i\pi(\alpha+1/2)/2}
    \left(\frac{\eta}{\eta_I}\right)^n
    H_\alpha^{(1)}(-k\eta)\:,   \qquad \text{with} \: \: \:
    \alpha\equiv n+\frac{1}{2}\:.
    \label{eq:inflationary_mode_function}
\end{equation}
The overall phase has been chosen such that the solution satisfies both the positive-frequency Bunch-Davies initial condition and the Wronskian normalization given in Eq.~\eqref{eq:wronskian}.

For later use, it will be convenient to recast this expression in a more physically transparent form so as to isolate the superhorizon normalization, namely
\begin{equation}
    A_k(\eta)=A_{k*}\,u_\alpha(-k\eta)\:,
    \label{eq:mode_function_factorized}
\end{equation}
where
\begin{equation}
    A_{k*}=
    -i\;
    \frac{2^{\alpha-1}\Gamma(\alpha)}
    {\sqrt{\pi f_I}}\,
    \frac{(-k\eta_I)^{-n}}{\sqrt{k}}\,
    e^{i\pi(\alpha+1/2)/2}\;,
    \label{eq:superhorizon_amplitude}
\end{equation}
and
\begin{equation}
    u_\alpha(x)=
    \frac{i\pi x^\alpha}
    {2^\alpha\Gamma(\alpha)}
    H_\alpha^{(1)}(x)\;, \qquad \text{where} \:\:\: x\equiv -k\eta\:.
    \label{eq:mode_function_shape}
\end{equation}
At $\alpha=0,-1,-2,\ldots$, where the separate factors contain a Gamma-function pole, we use the unfactorized expression~\eqref{eq:inflationary_mode_function}.
The decomposition above is particularly useful for positive integer and half-integer values of $n$, for which $u_{n+\frac{1}{2}}(x)\to1$ as $|x|\ll1$. For these choice of parameter ranges, $A_{k*}$ represents the asymptotic superhorizon amplitude of the gauge-field mode. Consequently, in such cases, $A_{k^*}$ can be interpreted to be the constant superhorizon amplitude of the mode function \cite{Motta:2012rn}. Importantly, the magnetic and electric fields depend on $A_k$ and $A_k'$, respectively.

\subsection{Magnetic and electric spectra}

We use magnetic and electric power spectra per transverse polarization, per logarithmic interval in $k$. Both polarizations have the same power. For each polarization the spectra are \cite{Ratra:1991bn}
\begin{equation}
    P_B(k,\eta)=
    \frac{k^5}{2\pi^2a^4(\eta)}
    f(\eta)|A_k(\eta)|^2\:,
    \label{eq:pb}
\end{equation}
and
\begin{equation}
    P_E(k,\eta)=
    \frac{k^3}{2\pi^2a^4(\eta)}
    f(\eta)|A_k'(\eta)|^2\:.
    \label{eq:pe}
\end{equation}
The total electromagnetic energy density includes both polarizations. Their multiplicity of two cancels the factor of $1/2$ in the energy density:
\begin{equation}
    \rho_{\rm EM}(\eta)=
    \int d\ln k\,
    \left[
    P_B(k,\eta)+P_E(k,\eta)
    \right]\:.
    \label{eq:electromagnetic_energy_density}
\end{equation}
Equations~\eqref{eq:pb} and \eqref{eq:pe} are valid both during inflation and in subsequent cosmological epochs. Once $f(\eta)$ has relaxed to unity, they reduce to the standard expressions for conformally coupled Maxwell theory.

The inflationary spectra in Eqs.~\eqref{eq:pb} and
\eqref{eq:pe}, evaluated at $\eta=\eta_I$, provide the initial
data for the post-inflationary evolution. A major finding of this work would be that these spectra alone are not sufficient to determine the subsequent
evolution; rather, the relative phase between $A_k(\eta_I)$ and
$A_k'(\eta_I)$ must also be retained as has been shown for a more general case in App~\ref{sec:appA}.

\section{Mode-matched electromagnetic spectra in the post-inflationary era}
\label{sec:modematch}

Having reviewed how the time-dependent gauge-kinetic coupling
$f(\eta)$ amplifies gauge-field fluctuations during inflation, we now
follow the magnetic and electric spectra after inflation ends.

We model the interval from the end of inflation, $\eta_I$, to the onset
of radiation domination, $\eta_{\rm reh}$, as an epoch dominated by a
fluid with constant effective equation of state $0\leq w\leq1$.
Matter-like expansion, $w\simeq0$, can arise from coherent inflaton
oscillations near a quadratic potential minimum
\cite{Turner:1983he,Kofman:1994rk,Kofman:1997yn,Allahverdi:2010xz},
or from temporary domination by primordial black holes formed through
the collapse of small-scale perturbations
\cite{Byalko:1977cy,Khlopov:1980mg,Khlopov:1985fch,Green:1997pr,
DeLuca:2021pls,RiajulHaque:2023cqe,Kim:2024gqp}.
At the other end of this range, kination gives $w\simeq1$ when scalar
kinetic energy dominates over potential energy
\cite{Spokoiny:1993kt,Joyce:1996cp,Peebles:1998qn,Peloso:1999dm,
Dimopoulos:2001ix,Pallis:2005bb,Ellis:2020krl,2021Galax...9...73D,
Bettoni:2021qfs}.
We take this epoch to last for
$N_{\rm reh}=\ln(a_{\rm reh}/a_I)$ $e$-folds before a sudden transition
to radiation domination.

We adopt vanishing conductivity throughout this interval as a limiting
thermal history:
\begin{equation}
    \sigma=0,
    \qquad
    \eta_I<\eta<\eta_{\rm reh}.
    \label{eq:zero_conductivity_assumption}
\end{equation}
Background domination by a nonthermal component does not itself imply
negligible current. The lossless model approximates an Ohmic gap when
\begin{equation*}
    \int_{\eta_I}^{\eta_{\rm reh}}\sigma(\eta)\,d\eta\ll1.
\end{equation*}
As we show below, a finite conductivity gap can modify the magnetic spectrum and hence the inferred late-time field strength. Matching the gauge-field mode and its derivative at the end of inflation retains the phase information needed to describe this evolution. It reveals a redistribution of power between the electric and magnetic sectors during the gap, which is missed if the two inflationary spectra are simply redshifted independently as radiation.

\subsection{Mode matching at the end of inflation}
\label{subsec:mode_matching}

Under the assumption of vanishing conductivity, and with the setting $f=1$ such that conformally invariant Maxwell electrodynamics gets restored at the end of inflation, the mode function $A_k(\eta)$ obeys the free wave equation in terms of conformal time:
\begin{equation}
    A_k''(\eta)+k^2A_k(\eta)=0\:.
    \label{eq:free_mode_equation}
\end{equation}
As expected, once the non-conformal coupling is switched off and no dissipative mechanism has yet appeared, the gauge field behaves as a free massless field in a conformally flat background. The general solution is a superposition of the two linearly independent positive and negative frequency eigenmodes,
\begin{equation}
    A_k(\eta)
    =
    c_1(k)f_{1}(k,\eta)
    +
    c_2(k)f_{2}(k,\eta)\:,
    \qquad {\rm where}\:\:\:
    f_1(k,\eta)=e^{-ik\eta}\:,
    \quad
    f_2(k,\eta)=e^{ik\eta}\:.
    \label{eq:akeq}
\end{equation}
The seemingly-arbitrary momentum-dependent coefficients $c_1(k)$ and $c_2(k)$ are not free; in fact, these are the ones that are uniquely fixed by demanding that $A_k(\eta)$ and its first derivative be continuous across the transition at time $\eta_I$ while matching smoothly onto the inflationary solution derived in Sec.~\ref{sec:inflationary_electrodynamics}. In the absence of a surface current, integrating $(f A_k')'+f k^2 A_k=0$ across the transition gives continuity of the canonical momentum $f A_k'$. The mode $A_k$ is continuous for regular matching, and with $f_I=1$ the momentum condition reduces to continuity of $A_k'$.

Imposing these matching conditions and solving the resulting linear system
gives
\begin{equation}
    c_1(k)
    =
    \frac{f_2'(k,\eta_I)A_k(\eta_I) - f_2(k,\eta_I)A_k'(\eta_I)}
    {\mathcal{W}[f_1(k,\eta_I),f_2(k,\eta_I)]}\:,
    \label{eq:c1}
\end{equation}
\begin{equation}
    c_2(k)
    =
    \frac{f_1(k,\eta_I)A_k'(\eta_I) - f_1'(k,\eta_I)A_k(\eta_I)}
    {\mathcal{W}[f_1(k,\eta_I),f_2(k,\eta_I)]}\:,
    \label{eq:c2}
\end{equation}
where $W$ denotes the Wronskian of the two eigenmodes evaluated at $\eta=\eta_I$, defined as
\begin{equation}
    \mathcal{W}[f_1(k,\eta_I),f_2(k,\eta_I)]
    \equiv f_1(k,\eta_I)f_2'(k,\eta_I) - f_1'(k,\eta_I)f_2(k,\eta_I)\:.
    \label{eq:wronsk}
\end{equation}
Equations~\eqref{eq:c1} and~\eqref{eq:c2} express the post-inflationary mode
function entirely in terms of two pieces of data at the transition, namely, the
value of the inflationary mode function $A_k(\eta_I)$ and its derivative
$A_k'(\eta_I)$. This is the crucial structural feature that will drive all of
our subsequent results. Because $c_1(k)$ and $c_2(k)$ each depend on
\emph{both} $A_k(\eta_I)$ and $A_k'(\eta_I)$, the post-inflationary solution
generically mixes what were, at the end of inflation, formally distinct
magnetic-like and electric-like contributions to the mode function.

Substituting the matched solution~\eqref{eq:akeq} into the generic definitions of the PMF and PEF power spectra,
Eqs.~\eqref{eq:pb} and~\eqref{eq:pe} with $f=1$, it is then straightforward to express the mode-matched PMF and PEF power spectra at any subsequent time (during the low-conductivity epoch) $\eta_I\leq\eta\leq\eta_{\rm reh}$ as
\begin{align}
    P_B(k,\eta)  =
    \frac{k^5}{2\pi^2a(\eta)^4}
    &\left[\left|c_1(k)\right|^2 \left|f_1(k,\eta)\right|^2
    +
    \left|c_2(k)\right|^2\left|f_2(k,\eta)\right|^2
    \right. \nonumber \\
    &\left.+
    2\operatorname{Re}\left(c_1(k)c_2(k)^*f_1(k,\eta)f_2(k,\eta)^*\right)
    \right]\:,
    \label{eq:pbgenform_setup}
\end{align}
\begin{align}
    P_E(k,\eta)
    =
    \frac{k^3}{2\pi^2a(\eta)^4}
    &\left[ \left|c_1(k)\right|^2 \left|f_1'(k,\eta)\right|^2
    +
    \left|c_2(k)\right|^2 \left|f_2'(k,\eta)\right|^2
    \right. \nonumber \\
    &\left.+
    2\operatorname{Re} \left(c_1(k)c_2(k)^*f_1'(k,\eta)f_2'(k,\eta)^*\right)
    \right]\:.
    \label{eq:pegenform_setup}
\end{align}
Both squared amplitudes have a positive cross term as written. The relative sign change follows from $f_1'f_2'^*=-k^2 f_1 f_2^*$: the contribution to $P_B$ is exactly opposite to that in $P_E$. The two powers can exchange energy even though their sum redshifts as radiation.

The inflationary data from Eq.~\eqref{eq:inflationary_mode_function} obey $A_k'(\eta_I)/k=-\mathcal A_k H_{\alpha-1}^{(1)}(y)$ if $A_k(\eta_I)=\mathcal A_k H_\alpha^{(1)}(y)$, with the same complex normalization $\mathcal A_k$. Define
\begin{equation}
    y\equiv\frac{k}{k_I},\qquad y_{\rm reh}\equiv\frac{k_{\rm reh}}{k_I},
    \qquad k_I=a_IH_I,\quad k_{\rm reh}=a_{\rm reh}H_{\rm reh},
    \label{eq:scale_ratio_defs}
\end{equation}
and write the phase as
\begin{equation}
    \phi=2k(\eta_{\rm reh}-\eta_I)
       =2\beta y\left(y_{\rm reh}^{-1}-1\right),\qquad
    \beta=\frac{2}{1+3w}.
    \label{eq:beta_def}
\end{equation}
The conformal duration follows by integrating $d\eta=da/(a^2H)$ through the constant-$w$ era. In the de Sitter approximation at the end of inflation, set $h=H_\alpha^{(1)}(y)$, $g=H_{\alpha-1}^{(1)}(y)$ and $\mathcal N=(a_I/a_{\rm reh})^4 H_I^4 y^5/(8\pi)$. The full mode-matched spectra are
\begin{align}
    P_B(k,\eta_{\rm reh}) &= \mathcal N |h\cos(\phi/2)-g\sin(\phi/2)|^2, \label{eq:pbgenform}\\
    P_E(k,\eta_{\rm reh}) &= \mathcal N |g\cos(\phi/2)+h\sin(\phi/2)|^2. \label{eq:pegenform}
\end{align}
These forms retain both the full Hankel functions and the finite duration of reheating. For instantaneous reheating $y_{\rm reh}=1$ and $\phi=0$, so the spectra recover their inflationary values. For a long conductivity gap, $y_{\rm reh}\ll1$, we use $\phi\simeq2\beta y/y_{\rm reh}$ in the asymptotic analysis below. This is an approximation to the phase; the omitted $2\beta y$ can still shift individual oscillations near $k_I$.

\subsection{Physical interpretation and energy conservation}
\label{subsec:physical_interpretation}

Mode matching redistributes energy between the magnetic and electric sectors. To see how, write $h\equiv H_\alpha^{(1)}(y)$ and $g\equiv H_{\alpha-1}^{(1)}(y)$ for the two Hankel functions in the inflationary solution~\eqref{eq:inflationary_mode_function}. At the end of inflation, each spectrum depends on just one of them, by Eqs.~\eqref{eq:pb} and~\eqref{eq:pe}. Table~\ref{tab:mode_energy} shows how both enter each spectrum at the end of reheating.

\begin{table}[!htbp]
\centering
\caption{Magnetic and electric power for a single mode $k$. The first two rows give the inflationary initial data. The last three rows give the terms in Eqs.~\eqref{eq:pbgenform} and~\eqref{eq:pegenform} at $\eta_{\rm reh}$: add them within each column and multiply by $(a_I/a_{\rm reh})^4 H_I^4 y^5/(8\pi)$ to recover the corresponding spectrum.}
\label{tab:mode_energy}
\begin{tabular}{@{}lcc@{}}
\toprule
 & \textbf{Magnetic sector} & \textbf{Electric sector} \\
\midrule
Mode at $\eta_I$ & $A_k(\eta_I)\propto h$ & $A'_k(\eta_I)\propto g$ \\
Inflationary power & $P_B^{(I)}(k)\propto y^5 |h|^2$ & $P_E^{(I)}(k)\propto y^5 |g|^2$ \\
\midrule
Phase-independent term & $\tfrac12(|h|^2+|g|^2)$ & $\tfrac12(|h|^2+|g|^2)$ \\
Cosine term & $+\tfrac12(|h|^2-|g|^2)\cos\phi$ & $-\tfrac12(|h|^2-|g|^2)\cos\phi$ \\
Sine (interference) term & $-\operatorname{Re}(hg^*)\sin\phi$ & $+\operatorname{Re}(hg^*)\sin\phi$ \\
\bottomrule
\end{tabular}
\end{table}

Neither post-inflationary spectrum descends from its inflationary counterpart alone. The phase $\phi=2\beta(y/y_{\rm reh})(1-y_{\rm reh})$ controls the mixing. For a long post-inflationary epoch ($y_{\rm reh}\ll1$), it reduces to $2\beta y/y_{\rm reh}$: the ratio $y/y_{\rm reh}=k/k_{\rm reh}$ then locates the mode relative to horizon re-entry at reheating. The inflationary amplitudes, their real cross-product and this phase together set the amplitude and scale dependence of each spectrum at $\eta=\eta_{\rm reh}$.\footnote{Appendix~\ref{sec:appA} expresses $P_B(k,\eta)$ and $P_E(k,\eta)$ in a quasi-model-independent form. Quantitative predictions still require a model of inflationary magnetogenesis to fix the relative phase between the gauge-field mode and its first derivative.}

Adding the columns cancels both oscillatory terms exactly, leaving
\begin{align} \label{eq:totenergycons}
    P_B(k,\eta_{\rm reh})+P_E(k,\eta_{\rm reh})&=\left(\dfrac{a_I}{a_{\rm reh}}\right)^4\times\dfrac{H_I^4y^5}{8\pi}\left(|H_\alpha^{(1)}(y)|^2+|H_{\alpha-1}^{(1)}(y)|^2\right) \nonumber \\
    &=\left(\dfrac{a_I}{a_{\rm reh}}\right)^4\times\left[P_B^{(I)}(k)+P_E^{(I)}(k)\right]\:,
\end{align}
Thus $a^4(P_B+P_E)$ is conserved mode by mode throughout the low-conductivity epoch. The physical electromagnetic energy density dilutes as radiation, by $(a_I/a_{\rm reh})^4$ between inflation's end and reheating. This is the consistency check on the matching at $\eta_I$: it neither creates nor destroys electromagnetic energy.

For numerical evaluation at reheating (Sec.~\ref{subsec:numeric}), Eqs.~\eqref{eq:pbgenform} and~\eqref{eq:pegenform} require the coupling $n$, the equation of state $w$, and the gap duration $N_{\rm reh}$, or equivalently $\alpha$, $\beta$ and $y_{\rm reh}$. Before that comparison, we derive the small- and large-scale asymptotics of the redistribution in four regimes: $\alpha>1$ ($n>1/2$), $1/2<\alpha<1$ ($0<n<1/2$), $0<\alpha<1/2$ ($-1/2<n<0$), and $\alpha<0$ ($n<-1/2$). We consider modes that re-enter before reheating first (Sec.~\ref{subsec:subhor}), then modes that remain outside the horizon throughout the post-inflationary epoch (Sec.~\ref{subsec:superhor}).

\subsection{Subhorizon asymptotics at the end of reheating}
\label{subsec:subhor}

We first consider comoving scales that exited the horizon during inflation
but subsequently re-entered before the end of the low-conductivity, post-inflationary epoch, \textit{i.e.,} the classical range of scales which are subhorizon at $\eta=\eta_{\rm reh}$. These are the physically important scales that classical observers can, in principle, probe directly. These scales satisfy
\begin{equation}
    y_{\rm reh}\ll y\ll1,
    \label{eq:subhorizon_range}
\end{equation}
so that both $y$ and $y/y_{\rm reh}$ are relevant expansion parameters: $y$
is small enough that the small-argument Hankel asymptotics apply, while
$y/y_{\rm reh}\gg1$ ensures the mode is deep inside the horizon at
reheating. Because the small-argument behavior of the Hankel functions
depends qualitatively on the sign and magnitude of $\alpha$, we must analyze
several distinct branches separately. Throughout, our strategy will remain the same -- expand $H_\alpha^{(1)}(y)$ and $H_{\alpha-1}^{(1)}(y)$ for small $y$, insert these into Eqs.~\eqref{eq:pbgenform} and~\eqref{eq:pegenform}, and compare the resulting subhorizon spectra to their counterparts evaluated directly at the end of inflation. Table~\ref{tab:subhorizon_branches} collects the resulting spectral slopes for all four branches.

\subsubsection{$\alpha>1$}
\label{subsubsec:subhor_alphgtr1}

For $\alpha>1$, the small-argument Hankel asymptotics are
\begin{equation}
    H_\alpha^{(1)}(y)
    \simeq
    -\frac{i}{\pi}\Gamma(\alpha)\left(\frac{2}{y}\right)^\alpha\:,
    \qquad
    H_{\alpha-1}^{(1)}(y)
    \simeq
    -\frac{i}{\pi}\Gamma(\alpha-1)\left(\frac{2}{y}\right)^{\alpha-1}\:.
    \label{eq:hankel_asymp_alphagtr1}
\end{equation}
Physically, this branch corresponds to a strongly super-adiabatically
amplified magnetic field at the end of inflation since the leading power of $y$
in $H_\alpha^{(1)}$ is steeper than in $H_{\alpha-1}^{(1)}$, so the magnetic
Hankel function dominates for $y\ll1$,
\begin{equation}
    \left|H_\alpha^{(1)}(y)\right|^2
    \gg
    \left|H_{\alpha-1}^{(1)}(y)\right|^2\:,
    \qquad
    \operatorname{Re}
    \left[
    H_\alpha^{(1)}(y)H_{\alpha-1}^{(1)}(y)^{*}
    \right]
    \simeq
    \frac{\Gamma(\alpha)\Gamma(\alpha-1)}{\pi^2}
    \left(\frac{2}{y}\right)^{2\alpha-1}\:.
    \label{eq:hankel_combos_alphagtr1}
\end{equation}
As a result, the cosine term in Eqs.~\eqref{eq:pbgenform}
and~\eqref{eq:pegenform} has the larger coefficient at small $y$, and the subhorizon spectra reduce to
\begin{equation}
    \frac{P_B(k,\eta_{\rm reh})}{M_{\rm Pl}^4}
    \simeq
    \left(\frac{a_I}{a_{\rm reh}}\right)^4
    \left(\frac{H_I}{M_{\rm Pl}}\right)^4
    \frac{2^{2\alpha}\Gamma(\alpha)^2}{8\pi^3}
    y^{5-2\alpha}
    \left[
    \frac12+\frac12\cos\left(\frac{2\beta y}{y_{\rm reh}}\right)
    \right]\:,
    \label{eq:pbsubhor_alphagtr1}
\end{equation}
\begin{equation}
    \frac{P_E(k,\eta_{\rm reh})}{M_{\rm Pl}^4}
    \simeq
    \left(\frac{a_I}{a_{\rm reh}}\right)^4
    \left(\frac{H_I}{M_{\rm Pl}}\right)^4
    \frac{2^{2\alpha}\Gamma(\alpha)^2}{8\pi^3}
    y^{5-2\alpha}
    \left[
    \frac12-\frac12\cos\left(\frac{2\beta y}{y_{\rm reh}}\right)
    \right]\:.
    \label{eq:pesubhor_alphagtr1}
\end{equation}
For comparison, the corresponding inflationary spectra in this branch scale is given by
\begin{equation}
    \frac{P_B^{(I)}(k)}{M_{\rm Pl}^4}
    =\left(\dfrac{H_I}{M_{\rm Pl}}\right)^4\times\dfrac{y^5}{8\pi}\left|H_\alpha^{(1)}(y)\right|^2\approx
    \left(\frac{H_I}{M_{\rm Pl}}\right)^4
    \frac{2^{2\alpha}\Gamma(\alpha)^2}{8\pi^3}
    y^{5-2\alpha}\:,
    \label{eq:pbinfcase1}
\end{equation}
\begin{equation}
    \frac{P_E^{(I)}(k)}{M_{\rm Pl}^4}
   =\left(\dfrac{H_I}{M_{\rm Pl}}\right)^4\times\dfrac{y^5}{8\pi}\left|H_{\alpha-1}^{(1)}(y)\right|^2\approx
    \left(\frac{H_I}{M_{\rm Pl}}\right)^4
    \frac{2^{2\alpha-2}\Gamma(\alpha-1)^2}{8\pi^3}
    y^{7-2\alpha}\:.
    \label{eq:peinfcase1}
\end{equation}
Comparing Eqs.~\eqref{eq:pbsubhor_alphagtr1}--\eqref{eq:pesubhor_alphagtr1}
with Eqs.~\eqref{eq:pbinfcase1}--\eqref{eq:peinfcase1}, we find that the subhorizon EM spectra at $\eta=\eta_{\rm reh}$ are related to their inflationary counterparts (i.e., for scales which were initially superhorizon at the end of inflation and have re-entered since) as
\begin{equation}
    \frac{P_B(k,\eta_{\rm reh})}{M_{\rm Pl}^4}
    \simeq
    \left(\frac{a_I}{a_{\rm reh}}\right)^4
    \left[\frac12+\frac12\cos\left(\frac{2\beta y}{y_{\rm reh}}\right)
    \right]
    \frac{P_B^{(I)}(k)}{M_{\rm Pl}^4}\:,
    \label{eq:pbrel1}
\end{equation}
\begin{equation}
    \frac{P_E(k,\eta_{\rm reh})}{M_{\rm Pl}^4}
    \simeq
    \left(\frac{a_I}{a_{\rm reh}}\right)^4
    \left[\frac12-\frac12\cos\left(\frac{2\beta y}{y_{\rm reh}}\right)
    \right]
    \frac{4(\alpha-1)^2}{y^2}
    \frac{P_E^{(I)}(k)}{M_{\rm Pl}^4}\:.
    \label{eq:perel1}
\end{equation}
The physical content of these two relations is markedly different for the two spectra. Eq.~\eqref{eq:pbrel1} shows that the shape of the post-inflationary PMF spectrum is essentially unchanged from its
inflationary value, apart from the expected $a^{-4}$  redshift-scaling factor and a superposed rapid oscillation in $y$. Eq.~\eqref{eq:perel1}, by
contrast, shows that the PEF spectrum acquires an additional factor proportional to $y^{-2}$ relative to its inflationary shape. In terms of spectral indices, this
corresponds to a shift $\tilde{n}_E=n_E-2$ across subhorizon scales, with $n_E$ denoting the original inflationary value. Since $y\ll1$ throughout the subhorizon range, this shift enhances power at larger scales (smaller $y$) relative to the naively redshifted inflationary spectrum. Naturally, the superposed sinusoidal oscillations and redshift scaling are also present in the PEF spectrum, which also contains an overall factor of $4(\alpha-1)^2$ coming from the asymptotic expansion.

The leading terms in Eqs.~\eqref{eq:pbrel1} and~\eqref{eq:perel1} add to the diluted dominant inflationary magnetic power, up to the subleading electric contribution omitted by the expansion. Conservation itself does not require averaging: the full interference terms cancel at each phase in Eq.~\eqref{eq:totenergycons}. An oscillation average gives the envelopes corresponding to equal sharing of the leading power:
\begin{equation}
    \overline{\frac12+\frac12\cos\left(\frac{2\beta y}{y_{\rm reh}}\right)}
    =
    \overline{\frac12-\frac12\cos\left(\frac{2\beta y}{y_{\rm reh}}\right)}
    \to
    \frac12\:,
    \label{eq:oscillation_average_alphagtr1}
\end{equation}
we find that the
oscillation-averaged total spectrum satisfies
\begin{equation}
    \bar{P}_B(k,\eta_{\rm reh})+\bar{P}_E(k,\eta_{\rm reh})\approx\left(\dfrac{a_I}{a_{\rm reh}}\right)^4\times\dfrac{1}{2}\left[P_B^{(I)}(k)+\dfrac{4(\alpha-1)^2}{y^2}P_E^{(I)}(k)\right]\:.
\end{equation}
Given this, based on the forms of the inflationary spectra in Eqs. \eqref{eq:pbinfcase1} and \eqref{eq:peinfcase1}, it is straightforward to observe that they are related as
\begin{equation}
    P_E^{(I)}(k)\approx\dfrac{y^2}{4(\alpha-1)^2}P_B^{(I)}(k)\:,
\end{equation}
which, together with the previous expression, immediately implies
\begin{equation} \label{eq:totpoweroscavg}
    \bar{P}_B(k,\eta_{\rm reh})+\bar{P}_E(k,\eta_{\rm reh})\approx\left(\dfrac{a_I}{a_{\rm reh}}\right)^4\times P_B^{(I)}(k)\:.
\end{equation}
consistent with Eq.~\eqref{eq:totenergycons} to leading order in this branch, where $P_B^{(I)}(k)\gg P_E^{(I)}(k)$ for $y\ll1$. At this point, for the currently-chosen branch $\alpha>1$, we recall that we have $P_B^{(I)}(k)\gg P_E^{(I)}(k)$ for all $k\ll k_I$, which is the region of classical interest (this is also borne out by the numerically evaluated spectra shown later in Sec. \ref{subsec:numeric}). Thus, Eq. \eqref{eq:totpoweroscavg} indeed holds as an approximate version of the exact energy conservation condition given in Eq. \eqref{eq:totenergycons}, emerging consistently through asymptotic analysis under the assumption of $\alpha>1$. In practice, the subhorizon growth of the post-inflationary PEF spectrum signaled by Eq.~\eqref{eq:perel1} occurs by effectively borrowing half of the energy content from the original inflationary strong PMF spectrum (which dominates over its PEF counterpart), while the other half is retained by the post-inflationary PMF spectrum. Similar relations as Eq.~\eqref{eq:totpoweroscavg} hold true for all the subsequent cases where we focus separately on distinct branches of $\alpha$, depending on whether $P_B^{(I)}(k)$ or $P_E^{(I)}(k)$ provides the dominant contribution in each case.

\subsubsection{$1/2<\alpha<1$}
\label{subsubsec:subhor_alphbet121}

In this branch, the small-argument Hankel function asymptotics are given by
\begin{equation}
    H_\alpha^{(1)}(y)\approx-i\dfrac{2^\alpha\Gamma(\alpha)}{\pi}y^{-\alpha}\:,\:\:H_{\alpha-1}^{(1)}(y)\approx\dfrac{2^{1-\alpha}\left[1+i\cot(\alpha\pi)\right]}{\Gamma(\alpha)}y^{\alpha-1}\:.
\end{equation}
Thus, for $1/2<\alpha<1$, the leading small-argument behavior of
$H_\alpha^{(1)}(y)$ is unchanged from Eq.~\eqref{eq:hankel_asymp_alphagtr1},
but $H_{\alpha-1}^{(1)}(y)$ now involves a negative power that competes
differently against the $y^{-\alpha}$ scaling of $H_\alpha^{(1)}$. Therefore, we have
\begin{equation}
    \left|H_\alpha^{(1)}(y)\right|^2\pm\left|H_{\alpha-1}^{(1)}(y)\right|^2\approx \dfrac{2^{2\alpha}\Gamma(\alpha)^2}{\pi^2}y^{-2\alpha}\:,
\end{equation}
\begin{equation}
    \textrm{Re}\left(H_\alpha^{(1)}(y)H_{\alpha-1}^{(2)}(y)\right)\approx-\dfrac{2}{\pi y}\cot(\alpha\pi)\:.
\end{equation}

Working through the resulting combinations, one finds that the cosine term again dominates the sine term, and the subhorizon spectra take the same formal shape as Eqs.~\eqref{eq:pbsubhor_alphagtr1}
and~\eqref{eq:pesubhor_alphagtr1}. What changes in this branch is the small-$y$ form of the inflationary PEF spectrum itself, which now involves a cosecant-squared factor characteristic of the Hankel function expansion near a half-integer index. More explicitly,
\begin{equation}
    M_{\rm Pl}^{-4}P_B(k,\eta_{\rm reh})\approx\left(\dfrac{a_I}{a_{\rm reh}}\right)^4\left(\dfrac{H_I}{M_{\rm Pl}}\right)^4\times\dfrac{2^{2\alpha}\Gamma(\alpha)^2}{8\pi^3}y^{5-2\alpha}\times\dfrac{1}{2}\left[1+\cos\left(\dfrac{2\beta y}{y_{\rm reh}}\right)\right]\:,
\end{equation}
\begin{equation}
    M_{\rm Pl}^{-4}P_E(k,\eta_{\rm reh})\approx\left(\dfrac{a_I}{a_{\rm reh}}\right)^4\left(\dfrac{H_I}{M_{\rm Pl}}\right)^4\times\dfrac{2^{2\alpha}\Gamma(\alpha)^2}{8\pi^3}y^{5-2\alpha}\times\dfrac{1}{2}\left[1-\cos\left(\dfrac{2\beta y}{y_{\rm reh}}\right)\right]\:.
\end{equation}

Comparing the subhorizon and inflationary spectra in this branch, the PMF spectrum retains its shape as in Eq.~\eqref{eq:pbrel1}, while the PEF spectrum reveals something interesting. For the convenience of the reader, let us first quote the inflationary spectra for this branch
\begin{equation}
    M_{\rm Pl}^{-4}P_B^{(I)}(k)=\left(\dfrac{H_I}{M_{\rm Pl}}\right)^4\times\dfrac{y^5}{8\pi}\left|H_\alpha^{(1)}(y)\right|^2\approx\left(\dfrac{H_I}{M_{\rm Pl}}\right)^4\times\dfrac{2^{2\alpha}\Gamma(\alpha)^2}{8\pi^3}y^{5-2\alpha}\:,
\end{equation}
\begin{equation}
    M_{\rm Pl}^{-4}P_E^{(I)}(k)=\left(\dfrac{H_I}{M_{\rm Pl}}\right)^4\times\dfrac{y^5}{8\pi}\left|H_{\alpha-1}^{(1)}(y)\right|^2\approx\left(\dfrac{H_I}{M_{\rm Pl}}\right)^4\times\dfrac{2^{-2(\alpha-1)}\textrm{cosec}^2(\alpha\pi)}{8\pi\Gamma(\alpha)^2}y^{3+2\alpha}\:.
\end{equation}
Clearly, the asymptotic form of $P_E^{(I)}(k)$ is now different for $1/2<\alpha<1$, compared to what we had earlier for $\alpha>1$. Consequently, the electromagnetic spectra at $\eta=\eta_{\rm reh}$ are related to their inflationary counterparts at $\eta=\eta_I$ as
\begin{equation}
    M_{\rm Pl}^{-4}P_B(k,\eta_{\rm reh})\approx\left(\dfrac{a_I}{a_{\rm reh}}\right)^4\times\dfrac{1}{2}\left[1+\cos\left(\dfrac{2\beta y}{y_{\rm reh}}\right)\right]\times M_{\rm Pl}^{-4}P_B^{(I)}(k)\:,
\end{equation}
\begin{equation}
    M_{\rm Pl}^{-4}P_E(k,\eta_{\rm reh})\approx\left(\dfrac{a_I}{a_{\rm reh}}\right)^4\times\dfrac{1}{2}\left[1-\cos\left(\dfrac{2\beta y}{y_{\rm reh}}\right)\right]\times\dfrac{2^{4\alpha-2}\Gamma(\alpha)^4\sin^2(\alpha\pi)}{\pi^2y^{2(2\alpha-1)}}\times M_{\rm Pl}^{-4}P_E^{(I)}(k)\:.
\end{equation}

While the spectral shape of the magnetic power spectrum remains unchanged, the resulting effective electric spectral index shift is, once again, modified. However, the change is not the same as that for $\alpha>1$, as the effective electric spectral index on subhorizon scales in this case is given by $\tilde{n}_E=n_E-2(2\alpha-1)$. Since we have $1/2<\alpha<1$, this implies $n_E-2<\tilde{n}_E<n_E$, \emph{i.e.}, power grows towards smaller values of $y$ compared to the inflationary spectrum although somewhat less
steeply than in the $\alpha>1$ branch. There is also a non-trivial $\alpha$-dependent algebraic factor coming from the leading-order expansion of the Hankel functions. Since $2\alpha-1\in(0,1)$ throughout this branch, we again have $n_E-2<n_E-2(2\alpha-1)<n_E$, \textit{i.e.,} the subhorizon PEF spectrum grows towards smaller $y$ relative to the inflationary shape, though somewhat less
steeply than in the $\alpha>1$ branch.

Applying the same oscillation averaging as in the previous Sec.~\ref{subsubsec:subhor_alphgtr1}, we obtain a similar approximate condition in this case for the conservation of total energy given by
\begin{equation} \label{eq:here}
    \bar{P}_B(k,\eta_{\rm reh})+\bar{P}_E(k,\eta_{\rm reh})\approx\left(\dfrac{a_I}{a_{\rm reh}}\right)^4\times P_B^{(I)}(k)\:.
\end{equation}
This is formally identical to Eq.~\eqref{eq:totpoweroscavg}. In this case as well, one finds $P_B^{(I)}(k)\gg P_E^{(I)}(k)$, which enables us to interpret Eq.~\eqref{eq:here} as an approximate version of the energy conservation relation consistent with the asymptotic analysis.

\subsubsection{$0<\alpha<1/2$}
\label{subsubsec:subhor_alphbet012}

The situation changes qualitatively once $\alpha$ drops below $1/2$. In this case, the Hankel asymptotics for small $y$ may be expressed as
\begin{equation}
    H_\alpha^{(1)}(y)\approx -i\dfrac{2^\alpha\Gamma(\alpha)}{\pi}y^{-\alpha}\:,\:\:H_{\alpha-1}^{(1)}(y)\approx\dfrac{2^{1-\alpha}\left[1+i\cot(\alpha\pi)\right]}{\Gamma(\alpha)}y^{\alpha-1}\:.
\end{equation}
Although these asymptotics individually look the same as in the previous two cases, it is important to note that $y^{\alpha-1}$ now grows faster than $y^{-\alpha}$, which leads to
\begin{equation}
    \left|H_\alpha^{(1)}(y)\right|^2\pm\left|H_{\alpha-1}^{(1)}(y)\right|^2\approx\pm\dfrac{2^{2(1-\alpha)}\textrm{cosec}^2(\alpha\pi)}{\Gamma(\alpha)^2}y^{2(\alpha-1)}\:,
\end{equation}
\begin{equation}
    \textrm{Re}\left(H_\alpha^{(1)}(y)H_{\alpha-1}^{(2)}(y)\right)\approx-\dfrac{2}{\pi y}\cot(\alpha\pi)\:,
\end{equation}
where the first combination is evidently different from what was obtained in the previous two cases. In this branch, $y^{-(1-\alpha)}$, the leading power controlling $H_{\alpha-1}^{(1)}(y)$, grows \emph{faster} as $y\to 0$ than $y^{-\alpha}$, the leading power controlling $H_\alpha^{(1)}(y)$. The PEF-related Hankel function therefore dominates the small-$y$ expansion, reversing the hierarchy found in the two previous branches.

Using the above expressions, one can easily see that the  cosine term in Eqs.~\eqref{eq:pbgenform} and~\eqref{eq:pegenform} still dominates the sine term, which leads to
\begin{equation}
    M_{\rm Pl}^{-4}P_B(k,\eta_{\rm reh})\approx \left(\dfrac{a_I}{a_{\rm reh}}\right)^4\left(\dfrac{H_I}{M_{\rm Pl}}\right)^4\times\dfrac{2^{2(1-\alpha)}\textrm{cosec}^2(\alpha\pi)}{8\pi\ \Gamma(\alpha)^2}y^{3+2\alpha}\times\dfrac{1}{2}\left[1-\cos\left(\dfrac{2\beta y}{y_{\rm reh}}\right)\right]\:,
\end{equation}
\begin{equation}
    M_{\rm Pl}^{-4}P_E(k,\eta_{\rm reh})\approx \left(\dfrac{a_I}{a_{\rm reh}}\right)^4\left(\dfrac{H_I}{M_{\rm Pl}}\right)^4\times\dfrac{2^{2(1-\alpha)}\textrm{cosec}^2(\alpha\pi)}{8\pi\ \Gamma(\alpha)^2}y^{3+2\alpha}\times\dfrac{1}{2}\left[1+\cos\left(\dfrac{2\beta y}{y_{\rm reh}}\right)\right]\:.
\end{equation}
On the other hand, the inflationary spectra in this case are given by
\begin{equation}
    M_{\rm Pl}^{-4}P_B^{(I)}(k)=\left(\dfrac{H_I}{M_{\rm Pl}}\right)^4\times\dfrac{y^5}{8\pi}\left|H_\alpha^{(1)}(y)\right|^2\approx\left(\dfrac{H_I}{M_{\rm Pl}}\right)^4\times\dfrac{2^{2\alpha}\Gamma(\alpha)^2}{8\pi^3}y^{5-2\alpha}\:,
\end{equation}
\begin{equation}
    M_{\rm Pl}^{-4}P_E^{(I)}(k)=\left(\dfrac{H_I}{M_{\rm Pl}}\right)^4\times\dfrac{y^5}{8\pi}\left|H_{\alpha-1}^{(1)}(y)\right|^2\approx\left(\dfrac{H_I}{M_{\rm Pl}}\right)^4\times\dfrac{2^{-2(\alpha-1)}\textrm{cosec}^2(\alpha\pi)}{8\pi\Gamma(\alpha)^2}y^{3+2\alpha}\:.
\end{equation}

Hence, the subhorizon electromagnetic spectra at $\eta=\eta_{\rm reh}$ are related to the initial inflationary forms at $\eta=\eta_{I}$ via the following relations:
\begin{equation}
    M_{\rm Pl}^{-4}P_B(k,\eta_{\rm reh})\approx\left(\dfrac{a_I}{a_{\rm reh}}\right)^4\times\dfrac{1}{2}\left[1-\cos\left(\dfrac{2\beta y}{y_{\rm reh}}\right)\right]\times\dfrac{2^{2-4\alpha}\pi^2\textrm{cosec}^2(\alpha\pi)}{\Gamma(\alpha)^4}y^{2(2\alpha-1)}\times M_{\rm Pl}^{-4}P_B^{(I)}(k)\:,
\end{equation}
\begin{equation}
    M_{\rm Pl}^{-4}P_E(k,\eta_{\rm reh})\approx\left(\dfrac{a_I}{a_{\rm reh}}\right)^4\times\dfrac{1}{2}\left[1+\cos\left(\dfrac{2\beta y}{y_{\rm reh}}\right)\right]\times M_{\rm Pl}^{-4}P_E^{(I)}(k)\:.
\end{equation}
This indicates that the now it is the PEF spectrum that traces the inflationary PEF spectral shape, \emph{modulo} standard redshift evolution and superposed rapid oscillations, while the PMF spectrum has a modified scale-dependence. The effective magnetic spectral index is now shifted as $\tilde{n}_B=n_B+2(2\alpha-1)$, with $n_B$ being the spectral index of the inflationary spectrum. In this case, $0<\alpha<1/2$ implies $n_B-2<\tilde{n}_B<n_B$, which indicates relative growth of PMF power at smaller $y$ compared to the spectral shape of the inflationary spectrum, across the subhorizon range of scales at $\eta=\eta_{\rm reh}$. There is also a non-trivial $\alpha$-dependent constant factor appearing in the PMF spectrum that is well-behaved for non-integer values of $\alpha$, similar to what was seen in the previous case for the PEF spectrum.

In this branch, the approximate form of the energy conservation relation is altered compared to the earlier two cases (Sec. \ref{subsubsec:subhor_alphgtr1} and \ref{subsubsec:subhor_alphbet121}), and is instead found to be
\begin{equation}
    \bar{P}_B(k,\eta_{\rm reh})+\bar{P}_E(k,\eta_{\rm reh})\approx\left(\dfrac{a_I}{a_{\rm reh}}\right)^4\times P_E^{(I)}(k)\:.
\end{equation}
This indeed serves as the required consistency relation, as one has $P_E^{(I)}(k)\gg P_B^{(I)}(k)$ at small $y$ for $0<\alpha<1/2$. The physical roles of the two sectors have effectively reversed relative to the $\alpha>1$ branch: in the leading, deep-subhorizon oscillation average, the two sectors share the dominant initial electric power equally.

\subsubsection{$\alpha<0$}
\label{subsubsec:subhor_alphlss0}

Finally, for $\alpha<0$ the small-argument Hankel asymptotics change form
once more, since the index of the relevant Bessel function of the second
kind becomes formally negative, introducing an additional cosecant-type
prefactor into the leading term of $H_\alpha^{(1)}(y)$ itself, \textit{i.e.,}
\begin{equation}
    H_\alpha^{(1)}(y)\approx\dfrac{2^{-\alpha}\left[1+i\cot(\alpha\pi)\right]}{\Gamma(\alpha+1)}y^\alpha\:,\:\:H_{\alpha-1}^{(1)}(y)\approx\dfrac{2^{1-\alpha}\left[1+i\cot(\alpha\pi)\right]}{\Gamma(\alpha)}y^{\alpha-1}\:,
\end{equation}
which subsequently lead to
\begin{equation}
    \left|H_\alpha^{(1)}(y)\right|^2\pm\left|H_{\alpha-1}^{(1)}(y)\right|^2\approx\pm\dfrac{2^{2(1-\alpha)}\textrm{cosec}^2(\alpha\pi)}{\Gamma(\alpha)^2}y^{2(\alpha-1)}\:,
\end{equation}
\begin{equation}
    \textrm{Re}\left(H_\alpha^{(1)}(y)H_{\alpha-1}^{(2)}(y)\right)\approx\dfrac{2^{1-2\alpha}\csc^2(\alpha\pi)}{\Gamma(1+\alpha)\Gamma(\alpha)}y^{2\alpha-1}\:.
\end{equation}
At negative integer orders these leading combinations are understood by continuation of the Hankel functions, not by separate substitution into the poles of the trigonometric and gamma factors. Away from oscillatory cancellations, the cosine term has the larger coefficient at small $y$.  This leads to the following approximate forms of the post-inflationary electromagnetic spectra
\begin{equation}
    M_{\rm Pl}^{-4}P_B(k,\eta_{\rm reh})\approx \left(\dfrac{a_I}{a_{\rm reh}}\right)^4\left(\dfrac{H_I}{M_{\rm Pl}}\right)^4\dfrac{2^{2(1-\alpha)}\textrm{cosec}^2(\alpha\pi)}{8\pi\Gamma(\alpha)^2}y^{3+2\alpha}\times\dfrac{1}{2}\left[1-\cos\left(\dfrac{2\beta y}{y_{\rm reh}}\right)\right]\:,
\end{equation}
\begin{equation}
    M_{\rm Pl}^{-4}P_E(k,\eta_{\rm reh})\approx \left(\dfrac{a_I}{a_{\rm reh}}\right)^4\left(\dfrac{H_I}{M_{\rm Pl}}\right)^4\dfrac{2^{2(1-\alpha)}\textrm{cosec}^2(\alpha\pi)}{8\pi\Gamma(\alpha)^2}y^{3+2\alpha}\times\dfrac{1}{2}\left[1+\cos\left(\dfrac{2\beta y}{y_{\rm reh}}\right)\right]\:.
\end{equation}
These are formally identical to the expressions obtained in the previous case. However, the asymptotics for the inflationary spectra in the present case are no longer the same as those for the previous case.

Specifically, the asymptotics for $\alpha<0$ are given by
\begin{equation}
    M_{\rm Pl}^{-4}P_B^{(I)}(k)=\left(\dfrac{H_I}{M_{\rm Pl}}\right)^4\times\dfrac{y^5}{8\pi}\left|H_\alpha^{(1)}(y)\right|^2\approx\left(\dfrac{H_I}{M_{\rm Pl}}\right)^4\times\dfrac{2^{-2\alpha}\textrm{cosec}^2(\alpha\pi)}{8\pi\Gamma(\alpha+1)^2}y^{5+2\alpha}\:,
\end{equation}
\begin{equation}
    M_{\rm Pl}^{-4}P_E^{(I)}(k)=\left(\dfrac{H_I}{M_{\rm Pl}}\right)^4\times\dfrac{y^5}{8\pi}\left|H_{\alpha-1}^{(1)}(y)\right|^2\approx\left(\dfrac{H_I}{M_{\rm Pl}}\right)^4\times\dfrac{2^{-2(\alpha-1)}\textrm{cosec}^2(\alpha\pi)}{8\pi\Gamma(\alpha)^2}y^{3+2\alpha}\:.
\end{equation}

Hence,  we immediately find that the PEF spectrum again traces its inflationary shape up to the overall redshift and oscillatory factor, namely
\begin{equation}
    M_{\rm Pl}^{-4}P_E(k,\eta_{\rm reh})\approx\left(\dfrac{a_I}{a_{\rm reh}}\right)^4\times\dfrac{1}{2}\left[1+\cos\left(\dfrac{2\beta y}{y_{\rm reh}}\right)\right]\times M_{\rm Pl}^{-4}P_E^{(I)}(k)\:,
\end{equation}
while the PMF spectrum picks up an overall enhancement together with a
modified tilt, \textit{i.e.,}
\begin{equation}
    M_{\rm Pl}^{-4}P_B(k,\eta_{\rm reh})\approx\left(\dfrac{a_I}{a_{\rm reh}}\right)^4\times\dfrac{1}{2}\left[1-\cos\left(\dfrac{2\beta y}{y_{\rm reh}}\right)\right]\times\dfrac{4\alpha^2}{y^2}\times M_{\rm Pl}^{-4}P_B^{(I)}(k)\:.
\end{equation}
The corresponding shift in the effective magnetic spectral index $\tilde{n}_B=n_B-2$ -- in addition to the factor of $4\alpha^2$ multiplying the oscillatory transfer factor --  is formally identical in magnitude to the electric-index shift found for $\alpha>1$, but now acting on the magnetic rather than the electric spectrum. This implies that PMF power grows towards smaller $y$ relative to the shape of the inflationary PMF spectrum across the subhorizon range of scales at $\eta=\eta_{\rm reh}$.

As in the previous branch, $P_E^{(I)}(k)\gg P_B^{(I)}(k)$ here, and the oscillation-averaged total spectrum again satisfies
\begin{equation}
    \bar{P}_B(k,\eta_{\rm reh})+\bar{P}_E(k,\eta_{\rm reh})\approx\left(\dfrac{a_I}{a_{\rm reh}}\right)^4\times P_E^{(I)}(k)\:.
\end{equation}
confirming that the growing PMF spectrum on subhorizon scales is fueled by the dominant inflationary PEF spectrum.

\subsubsection{Unified summary for subhorizon spectra}
\label{subsubsec:subhor_summary}

The following results refer to leading envelopes. At a node of $1\pm\cos\phi$, terms dropped in the expansion can determine the pointwise power. For modes that re-enter before reheating ($y_{\rm reh}\ll y\ll1$), at fixed nonzero $n$ and sufficiently small $y$ for one initial sector to dominate, both envelopes inherit that sector's leading slope. This does not mean that their instantaneous powers are equal. To leading order the stronger sector carries the oscillatory factor $[1+\cos(2\beta y/y_{\rm reh})]/2$, and the weaker sector carries the complementary factor $[1-\cos(2\beta y/y_{\rm reh})]/2$. Averaging over rapid oscillations gives each sector half of the dominant inflationary power, diluted by $(a_I/a_{\rm reh})^4$, consistent with Eq.~\eqref{eq:totenergycons} at this order.

\begin{table}[!htbp]
\centering
\caption{Subhorizon spectral envelopes at reheating, with $n=\alpha-1/2$. The dominant column identifies the larger spectrum at the end of inflation. At reheating both envelopes scale as $y^q$; the last two columns give the change in slope relative to each sector's own inflationary spectrum, $\Delta n_X=\tilde n_X-n_X$ for $X=B,E$. A zero denotes an unchanged slope, not unchanged power.}
\label{tab:subhorizon_branches}
\begin{tabular}{@{}llcccc@{}}
\toprule
Coupling $n$ & Hankel index $\alpha$ & Dominant at $\eta_I$ & $q$ & $\Delta n_B$ & $\Delta n_E$ \\
\midrule
$n>1/2$    & $\alpha>1$     & Magnetic  & $4-2n$ & $0$  & $-2$ \\
$0<n<1/2$  & $1/2<\alpha<1$ & Magnetic  & $4-2n$ & $0$  & $-4n$ \\
$-1/2<n<0$ & $0<\alpha<1/2$ & Electric  & $4+2n$ & $4n$ & $0$ \\
$n<-1/2$   & $\alpha<0$     & Electric  & $4+2n$ & $-2$ & $0$ \\
\bottomrule
\end{tabular}
\end{table}

Table~\ref{tab:subhorizon_branches} gives slopes rather than absolute normalizations; the branch derivations above retain the $n$-dependent prefactors. The boundary values $n=-1/2,0,1/2$ are not part of the four open ranges tabulated here.

Since $y\ll1$ throughout the subhorizon range, both trends imply that the modified spectrum is generically enhanced towards larger scales (smaller $y$) relative to the redshifted inflationary shape, whenever $n<0$ affects
the magnetic sector, or whenever $n>0$ affects the electric sector. This observation is central to the discussion of late-time PMF estimates in Sec.~\ref{sec:late_time_pmf}, since it is the magnetic-sector enhancement in the $n<0$ branch that ultimately survives flux freezing and can measurably alter present-day magnetic field predictions.

\subsection{Superhorizon asymptotics at the end of reheating}
\label{subsec:superhor}

We now turn to modes that remain outside the horizon throughout the entire
low-conductivity epoch, satisfying the stronger hierarchy
\begin{equation}
  y\ll y_{\rm reh}\ll 1\:.
\label{eq:superhorizon_range}
\end{equation}
On these scales, the phase $x=k(\eta_{\rm reh}-\eta_I)$ is small. The magnetic and electric spectra need not preserve their inflationary slopes throughout this regime, since the initial and converted contributions can have different scale dependences. We therefore expand the full transfer amplitudes before identifying the leading contribution in each coupling range.

We expand the full transfer amplitudes in Eqs.~\eqref{eq:pbgenform} and~\eqref{eq:pegenform}, rather than first dropping terms as in the subhorizon envelopes. With $x=\phi/2=\beta y(y_{\rm reh}^{-1}-1)$, the relevant expansions are
\begin{equation}
    \cos x=1-x^2/2+O(x^4),\qquad \sin x=x+O(x^3).
    \label{eq:superhorizon_trigonometric_expansion}
\end{equation}
To leading order the two amplitudes are $h-xg$ and $g+xh$. In the long-gap limit $x\simeq\beta y/y_{\rm reh}$. The converted contribution and the initial weaker amplitude must be compared \emph{before} squaring or dropping either one. For fixed coupling away from the branch endpoints, the outer-branch enhanced formulas below assume that the converted amplitude dominates the weaker sector. For $m=|n|\in(0,1/2)$ the ratio of converted to original amplitudes in that sector scales as $y^{1-2m}/y_{\rm reh}$, up to coupling-dependent factors. Hence a converted slope can appear for a range below $k_{\rm reh}$ but cannot be the slope of the full spectrum as $k\to0$ at fixed $y_{\rm reh}$. The boundary orders $\alpha=0,1$ involve logarithmic small-$y$ terms and are not obtained by simply taking the limit of the enhanced terms below.

\subsubsection{$\alpha>1$}
\label{subsubsec:superhor_alphgtr1}

In the long-gap, conversion-dominated limit the leading amplitudes are $h$ and $xh$, with $x\simeq\beta y/y_{\rm reh}$. Thus the electric power is suppressed by $x^2$ relative to the magnetic power, but enhanced compared with its own redshifted inflationary value. This yields
\begin{equation}
    M_{\rm Pl}^{-4}P_B(k,\eta_{\rm reh})\approx\left(\dfrac{a_I}{a_{\rm reh}}\right)^4\left(\dfrac{H_I}{M_{\rm Pl}}\right)^4\times\dfrac{2^{2\alpha}\Gamma(\alpha)^2}{8\pi^3}y^{5-2\alpha}\:,
\end{equation}
\begin{equation}
    M_{\rm Pl}^{-4}P_E(k,\eta_{\rm reh})\approx\left(\dfrac{a_I}{a_{\rm reh}}\right)^4\left(\dfrac{H_I}{M_{\rm Pl}}\right)^4\times\left(\dfrac{2\beta}{y_{\rm reh}}\right)^2\times\dfrac{2^{2\alpha}\Gamma(\alpha)^2}{32\pi^3}y^{7-2\alpha}\:.
\end{equation}
Thus, the superhorizon spectra at the end of the post-inflationary epoch may be related to the superhorizon spectra at the end of inflation via
\begin{equation} \label{eq:superhorBalphagtr1}
    M_{\rm Pl}^{-4}P_B(k,\eta_{\rm reh})\approx\left(\dfrac{a_I}{a_{\rm reh}}\right)^4\times M_{\rm Pl}^{-4}P_B^{(I)}(k)\:,
\end{equation}
\begin{equation} \label{eq:superhorEalphagtr1}
    M_{\rm Pl}^{-4}P_E(k,\eta_{\rm reh})\approx\left(\dfrac{a_I}{a_{\rm reh}}\right)^4\times\left(\dfrac{2\beta}{y_{\rm reh}}\right)^2(\alpha-1)^2\times M_{\rm Pl}^{-4}P_E^{(I)}(k)\:.
\end{equation}

Eq.~\eqref{eq:superhorBalphagtr1} shows that the superhorizon PMF spectrum is, to leading order, simply the redshifted inflationary PMF spectrum, \textit{i.e.,} no shape distortion survives on these very large scales. The PEF spectrum, in contrast, retains the same scale-dependence as its inflationary counterpart. However, focusing on the amplitude, there is a large enhancement factor proportional to $y_{\rm reh}^{-2}$, which quantifies the relative enhancement of the actual mode-matched PEF spectrum compared to a simply redshifted version of the PEF spectrum since the end of inflation. This factor is expected from the result of Sec.~\ref{subsubsec:subhor_alphgtr1}, and corresponds to the saturation in scale dependence of Eq.~\eqref{eq:perel1}. The subhorizon envelope grows as $y^{-2}$ relative to the inflationary spectrum; on superhorizon scales, the transfer factor approaches a constant. Neither asymptote fixes the detailed shape at $y\sim y_{\rm reh}$.

As in the case of the subhorizon asymptotics derived earlier in Sec. \ref{subsec:subhor}, one has to keep in mind that the relations derived here hold in a strictly approximate sense. As noted before in Sec. \ref{subsubsec:subhor_alphgtr1}, the inflationary PMF spectrum $P_B^{(I)}(k)$ in this branch dominates over $P_E^{(I)}(k)$ in the small-$y$ regime. For $k_{\rm reh}\ll k\ll k_I$, averaging over rapid oscillations gives each sector one half of the dominant initial magnetic power at leading order. Thereafter, where no further relative growth occurs on superhorizon scales $k\ll k_{\rm reh}$, the post-inflationary PEF spectrum remains subdominant compared to the post-inflationary PMF spectrum in this branch $\alpha>1$ (as confirmed later numerically in Sec.~\ref{subsec:numeric}). This is precisely why Eq.~\eqref{eq:superhorBalphagtr1} holds in an approximate sense, as on scales $k\ll k_{\rm reh}$, the subdominant nature of $P_E(k,\eta_{\rm reh})$ implies most of the energy content of $P_B^{(I)}(k)$ gets channeled into $P_B(k,\eta_{\rm reh})$.

\subsubsection{$1/2<\alpha<1$}
\label{subsubsec:superhor_alphbet121}

Using the full transfer amplitudes, the resulting scalings in the long-gap superhorizon range where $|xh|\gg |g|$ are
\begin{equation}
    M_{\rm Pl}^{-4}P_B(k,\eta_{\rm reh})\approx\left(\dfrac{a_I}{a_{\rm reh}}\right)^4\left(\dfrac{H_I}{M_{\rm Pl}}\right)^4\times\dfrac{2^{2\alpha}\Gamma(\alpha)^2}{8\pi^3}y^{5-2\alpha}\:,
\end{equation}
\begin{equation}
    M_{\rm Pl}^{-4}P_E(k,\eta_{\rm reh})\approx\left(\dfrac{a_I}{a_{\rm reh}}\right)^4\left(\dfrac{H_I}{M_{\rm Pl}}\right)^4 \left(\dfrac{2\beta}{y_{\rm reh}}\right)^2\times\dfrac{2^{2\alpha}\Gamma(\alpha)^2}{32\pi^3}y^{7-2\alpha}\:,
\end{equation}
which are, as expected, identical to the absolute scalings obtained in the previous case $\alpha>1$. However, compared to the shapes of the respective inflationary spectra in this range of $\alpha$, the two sets of spectra are seen to be related as
\begin{equation}
     M_{\rm Pl}^{-4}P_B(k,\eta_{\rm reh})\approx\left(\dfrac{a_I}{a_{\rm reh}}\right)^4\times M_{\rm Pl}^{-4}P_B^{(I)}(k)\:,
\end{equation}
\begin{equation}
    M_{\rm Pl}^{-4}P_E(k,\eta_{\rm reh})\approx\left(\dfrac{a_I}{a_{\rm reh}}\right)^4\left(2\beta\right)^2\times\dfrac{2^{4\alpha-4}\Gamma(\alpha)^4y_{\rm reh}^{-2(2\alpha-1)}}{\pi^2\textrm{cosec}^2(\alpha\pi)}\left(\dfrac{y}{y_{\rm reh}}\right)^{-4(\alpha-1)}\times M_{\rm Pl}^{-4}P_E^{(I)}(k)\:.
\end{equation}
The superhorizon PMF spectrum thus traces the inflationary spectrum up to an overall redshift dilution factor, as in the previous case. However, the PEF spectrum interestingly shows a modified scale dependence even on superhorizon scales, where the effective electric spectral index is modified to $\tilde{n}_E=n_E-4(\alpha-1)$. The relative slope shift is positive here, whereas it is negative on subhorizon scales. Both statements refer to the range in which the converted contribution controls the affected spectrum. To see this, first note that the $y_{\rm reh}^{-2(2\alpha-1)}$ factor actually signifies the saturation of the growing spectrum at $y\sim y_{\rm reh}$, as indicated by the analogous expression of $M_{\rm Pl}^{-4}P_E(k,\eta_{\rm reh})$ on subhorizon scales whose slope was seen to grow as $y^{-2(2\alpha-1)}$ compared to $M_{\rm Pl}^{-4}P_E^{(I)}(k)$. Noting that $y\ll y_{\rm reh}$, and the fact that $1/2<\alpha<1$ for this branch, jointly imply that the factor $(y/y_{\rm reh})^{-4(\alpha-1)}$ grows smaller towards smaller values of $y$. Of course, this relative suppression could also be surmised simply from the quoted form of the spectral index $\tilde{n}_E=n_E-4(\alpha-1)$, but we write the PEF spectrum in the particular form given above, and discuss the role played by $y_{\rm reh}$, in order to precisely identify how the turnover occurs around $y\sim y_{\rm reh}$.

\subsubsection{$0<\alpha<1/2$}
\label{subsubsec:superhor_alphbet012}

In the long-gap superhorizon range where $|xg|\gg |h|$, the full transfer amplitudes give
\begin{equation}
    M_{\rm Pl}^{-4}P_B(k,\eta_{\rm reh})\approx\left(\dfrac{a_I}{a_{\rm reh}}\right)^4\left(\dfrac{H_I}{M_{\rm Pl}}\right)^4\times\left(\dfrac{2\beta}{y_{\rm reh}}\right)^2\times\dfrac{2^{2(1-\alpha)}\textrm{cosec}^2(\alpha\pi)}{32\pi\Gamma(\alpha)^2}y^{5+2\alpha}\:,
\end{equation}
\begin{equation}
    M_{\rm Pl}^{-4}P_E(k,\eta_{\rm reh})\approx\left(\dfrac{a_I}{a_{\rm reh}}\right)^4\left(\dfrac{H_I}{M_{\rm Pl}}\right)^4\times\dfrac{2^{2(1-\alpha)}\textrm{cosec}^2(\alpha\pi)}{8\pi\Gamma(\alpha)^2}y^{3+2\alpha}\:.
\end{equation}
These are related to the inflationary spectra as follows:
\begin{equation} \label{eq:superhorBalphabet012}
    M_{\rm Pl}^{-4}P_B(k,\eta_{\rm reh})\approx\left(\dfrac{a_I}{a_{\rm reh}}\right)^4\times\left(2\beta\right)^2\times\dfrac{2^{-4\alpha}\pi^2y_{\rm reh}^{2(2\alpha-1)}}{\Gamma(\alpha)^4\sin^2(\alpha\pi)}\left(\dfrac{y}{y_{\rm reh}}\right)^{4\alpha}\times M_{\rm Pl}^{-4}P_B^{(I)}(k)\:,
\end{equation}
\begin{equation} \label{eq:superhorEalphabet012}
    M_{\rm Pl}^{-4}P_E(k,\eta_{\rm reh})\approx\left(\dfrac{a_I}{a_{\rm reh}}\right)^4\times M_{\rm Pl}^{-4}P_E^{(I)}(k)\:.
\end{equation}
Thus, in this case, the superhorizon electric spectrum traces its original inflationary shape. On the other hand, the magnetic spectrum exhibits a modified scale dependence even on superhorizon scales, with the effective magnetic spectral index being modified as $\tilde{n}_B=n_B+4\alpha$. Here, we have written the relation between the two PMF spectra in a manner similar to how we wrote the relation for the PEF spectra in the previous case for $1/2<\alpha<1$. This serves to highlight the fact that the PMF spectrum is relatively enhanced on subhorizon scales until it reaches the saturated value (indicated by $y_{\rm reh}^{2(2\alpha-1)}$), following which the slope starts relatively decaying on superhorizon scales due to the factor $(y/y_{\rm reh})^{4\alpha}$. The fact that this is a decay is easy to see once we recall $y\ll y_{\rm reh}$ on superhorizon scales, and $0<\alpha<1/2$ implies $0<4\alpha<2$, which makes the factor a suppressing term as $y$ gets progressively smaller compared to $y_{\rm reh}$.

In this case, the situation is reversed compared to Sec. \ref{subsubsec:superhor_alphgtr1} and \ref{subsubsec:superhor_alphbet121}. The inflationary PEF spectrum $P_E^{(I)}(k)$ in this branch $0<\alpha<1/2$ dominates over $P_B^{(I)}(k)$ in the small-$y$ regime. For $k_{\rm reh}\ll k\ll k_I$, averaging over rapid oscillations gives the magnetic sector half of the initially dominant electric power, apart from the common redshift dilution. Thereafter, where no further relative growth occurs on superhorizon scales $k\ll k_{\rm reh}$, the post-inflationary PMF spectrum remains subdominant compared to the post-inflationary PEF spectrum in this branch $0<\alpha<1/2$ (as confirmed later numerically in Sec.~\ref{subsec:numeric}). Once again, this tells us why Eq. \eqref{eq:superhorEalphabet012} holds in an approximate sense, for scales that are $k\ll k_{\rm reh}$; the subdominant nature of $P_B(k,\eta_{\rm reh})$ implies most of the energy content of $P_E^{(I)}(k)$ is channeled into $P_E(k,\eta_{\rm reh})$.

\subsubsection{$\alpha<0$}
\label{subsubsec:superhor_alphlss0}

For fixed $\alpha<0$ with a sufficiently long gap that $|xg|\gg |h|$, the full transfer amplitudes give the following scalings:
\begin{equation}
    M_{\rm Pl}^{-4}P_B(k,\eta_{\rm reh})\approx\left(\dfrac{a_I}{a_{\rm reh}}\right)^4\left(\dfrac{H_I}{M_{\rm Pl}}\right)^4\times\left(\dfrac{2\beta}{y_{\rm reh}}\right)^2\times\dfrac{2^{2(1-\alpha)}\textrm{cosec}^2(\alpha\pi)}{32\pi\Gamma(\alpha)^2}y^{5+2\alpha}\:,
\end{equation}
\begin{equation}
    M_{\rm Pl}^{-4}P_E(k,\eta_{\rm reh})\approx\left(\dfrac{a_I}{a_{\rm reh}}\right)^4\left(\dfrac{H_I}{M_{\rm Pl}}\right)^4\times\dfrac{2^{2(1-\alpha)}\textrm{cosec}^2(\alpha\pi)}{8\pi\Gamma(\alpha)^2}y^{3+2\alpha}\:.
\end{equation}
As expected, these absolute scalings are identical to those in the previous case $0<\alpha<1/2$. However, the relative scalings with the inflationary spectra are given by
\begin{equation} \label{eq:superhorBalphaless0}
    M_{\rm Pl}^{-4}P_B(k,\eta_{\rm reh})\approx\left(\dfrac{a_I}{a_{\rm reh}}\right)^4\times\left(2\beta\right)^2\times\dfrac{\alpha^2}{y_{\rm reh}^2}\times M_{\rm Pl}^{-4}P_B^{(I)}(k)\:,
\end{equation}
\begin{equation}
    M_{\rm Pl}^{-4}P_E(k,\eta_{\rm reh})\approx\left(\dfrac{a_I}{a_{\rm reh}}\right)^4\times M_{\rm Pl}^{-4}P_E^{(I)}(k)\:.
\end{equation}
Thus, in this case, the superhorizon PMF and PEF spectra both trace the scale dependence of their respective inflationary counterparts. For the PEF spectrum, the tracing is nearly exact up to an overall redshift dilution factor. In contrast, for the PMF spectrum, there is an enhancement factor of $y_{\rm reh}^{-2}$, which quantifies the saturation of the growing subhorizon PMF spectrum for $\alpha<0$ around $y\sim y_{\rm reh}$, after which the inflationary scaling is restored on superhorizon scales.

\subsubsection{Unified summary for superhorizon spectra}
\label{subsubsec:suphor_summary}

To compare opposite couplings at the same scale, set $m=|n|$ and recall that $\alpha=1/2+n$. Table~\ref{tab:superhorizon_pairs} places the positive and negative branches in adjacent rows: changing the sign of $n$ exchanges the magnetic and electric roles.

\begin{table}[!htbp]
\centering
\caption{Superhorizon spectra at reheating ($y\ll y_{\rm reh}\ll1$), compared with each sector's own inflationary spectrum after the common $(a_I/a_{\rm reh})^4$ dilution. Results are at leading order.}
\label{tab:superhorizon_pairs}
\small
\setlength{\tabcolsep}{5pt}
\renewcommand{\arraystretch}{1.25}
\begin{tabular*}{\linewidth}{@{\extracolsep{\fill}}l
    >{\raggedright\arraybackslash}p{0.22\linewidth}
    >{\raggedright\arraybackslash}p{0.14\linewidth}
    >{\raggedright\arraybackslash}p{0.39\linewidth}@{}}
\toprule
Coupling & Unchanged spectrum & Affected spectrum & Superhorizon modification \\
\midrule
$n>1/2$    & Magnetic & Electric & Same slope; power enhanced by $F$ \\
$n<-1/2$   & Electric & Magnetic & Same slope; power enhanced by $F$ \\
\midrule
$0<n<1/2$  & Magnetic & Electric & Index shift $+2(1-2n)$ \\
$-1/2<n<0$ & Electric & Magnetic & Index shift $+2(1+2n)$ \\
\bottomrule
\end{tabular*}

\smallskip
\begin{minipage}{\linewidth}\raggedright\small
\textit{Conditions.} \emph{Unchanged} means the redshifted inflationary power is recovered to leading order. Here $F=[2\beta(|n|-1/2)/y_{\rm reh}]^2$ is the long-gap, conversion-dominated power enhancement, away from $|n|=1/2$. The inner-branch index shifts apply only while the converted contribution dominates; the original slope returns at sufficiently small $k$.
\end{minipage}
\end{table}

For $m>1/2$, \emph{both} slopes return to their inflationary values. What survives the turnover at $k\sim k_{\rm reh}$ is an amplitude enhancement: Eqs.~\eqref{eq:superhorEalphagtr1} and~\eqref{eq:superhorBalphaless0} give the same leading factor $F=[2\beta(m-1/2)/y_{\rm reh}]^2$ in the exchanged sectors. This is the conversion-dominated, long-gap result away from the branch endpoints. The factor is independent of $k$ at fixed reheating history.

For $0<m<1/2$, the affected spectrum instead gains $\delta=2(1-2m)>0$ in spectral index: $\tilde n_E=n_E+\delta$ for $n=+m$, or $\tilde n_B=n_B+\delta$ for $n=-m$. Relative to its value near the turnover, the converted contribution falls as $(y/y_{\rm reh})^\delta$ when measured against the redshifted inflationary spectrum. This is a slope of the converted contribution where it dominates, not a prediction that the full spectrum vanishes relative to its inflationary baseline as $y\to0$: the transfer relations in App.~\ref{sec:appA} retain the initial spectrum as well. For example, at $m=1/4$ the shift is $+1$ in the electric sector for $n=+1/4$ and in the magnetic sector for $n=-1/4$; the corresponding numerical profiles are compared in Figs.~\ref{fig:w0p1positiven} and~\ref{fig:w0p1negativen}. The boundary values $n=0,\pm1/2$ are not covered by these four branches.

\subsection{Comparison with numerically evaluated spectral profiles} \label{subsec:numeric}

In this section, we present the numerically evaluated results for the PMF and PEF spectra at the end of reheating based directly on Eqs. \eqref{eq:pbgenform} and \eqref{eq:pegenform}. The spectral profiles are shown for a few sets of benchmark values of the parameters $(n,w,N_{\rm reh})$ which serve to demonstrate the essential consequences of the mode-matching prescription. The numerically evaluated spectra are shown for $y<1$, \textit{i.e.}, $k<k_I$ which covers the classically interesting range of comoving scales that were outside the horizon at the end of inflation. For each chosen number of $e$-foldings of the post-inflationary epoch, the plotted range of scales covers the entire subhorizon regime and part of the superhorizon regime at the end of reheating, therefore displaying each spectral profile across both of the qualitatively distinct domains.

Plotting the electromagnetic spectra in terms of the rescaled dimensionless variable $y=k/k_I$ enables one to globally factor out the dependence on the Hubble parameter of inflation $H_I$. This owes its origin to the structure of Eqs. \eqref{eq:pbgenform} and \eqref{eq:pegenform}, where the role of $H_I$ is twofold: \textit{(i)} setting the comoving scale $k_I$ at the end of inflation, and \textit{(ii)} providing the overall quartic scaling factor $H_I^4$. The benchmark panels display $P_{B,E}(k,\eta_{\rm reh})/(\pi H_I^4)$ as functions of $y=k/k_I$. The common $1/\pi$ in the plotted units applies to both the matched and the redshift-only curves. It has no effect on spectral slopes or ratios but must be included when reading absolute powers in the convention of Eqs.~\eqref{eq:pb} and~\eqref{eq:pe}. For illustrative purpose, we numerically compute the electromagnetic spectra at the end of reheating for the three benchmark values of the background EoS parameter $w=0.1$, $0.5$, and $1$. In each post-inflationary background, we show the mode-matched PMF and PEF spectral profiles (in solid lines) corresponding to six representative values of the non-conformal coupling parameter $n=\pm0.25$, $\pm2$, and $\pm3$. These six values are chosen to demonstrate the asymptotic features corresponding to different branches of $n$ that have been derived analytically in Sec. \ref{subsec:subhor} and \ref{subsec:superhor}. For direct comparison, the plots also contain the inflationary PMF and PEF spectra redshifted up to the end of reheating with the dilution factor $(a_I/a_{\rm reh})^4$ (in dashed lines), which clearly illustrates the impact of the mode-matching procedure on the predicted post-inflationary spectra when there is an intermediate low-conductivity regime.

\begin{figure}[!htbp]
    \centering
    {\benchmarkplot{B}{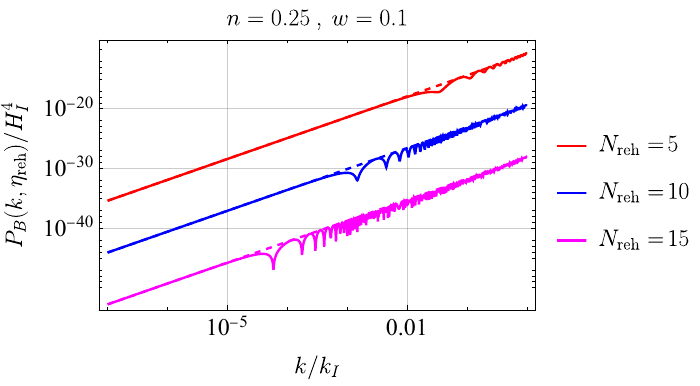}}
    {\benchmarkplot{E}{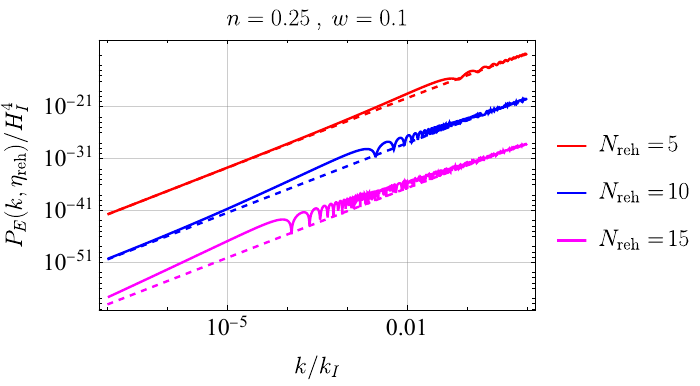}}
    \quad
    {\benchmarkplot{B}{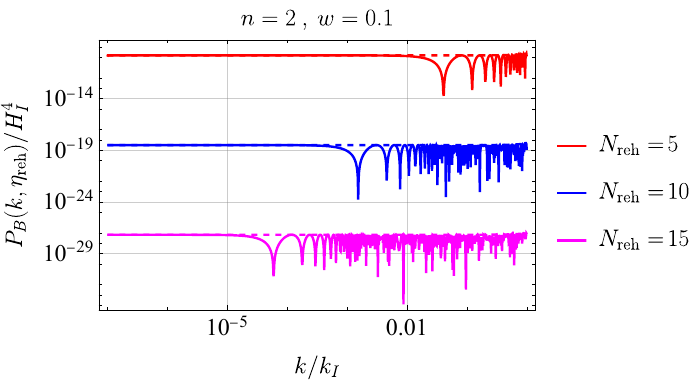}}
    {\benchmarkplot{E}{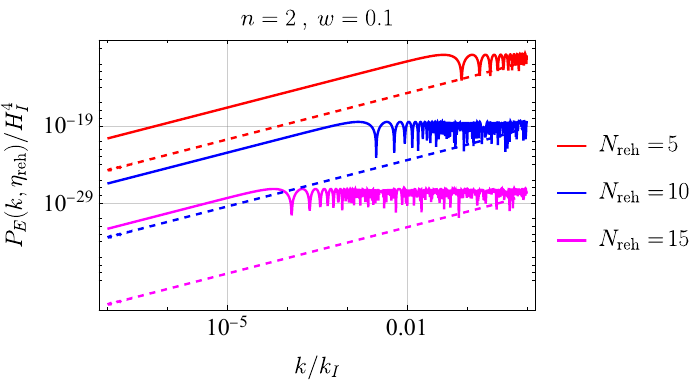}}
    \quad
    {\benchmarkplot{B}{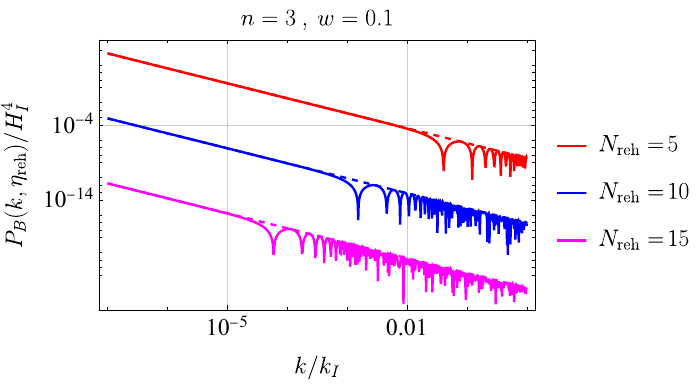}}
    {\benchmarkplot{E}{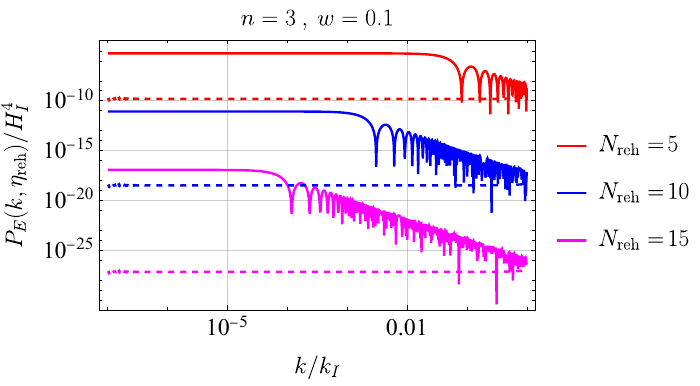}}
    \caption{Numerically evaluated profiles of the dimensionless magnetic (left column) and electric (right column) power spectra at the end of reheating $\eta=\eta_{\rm reh}$ shown for the background EoS parameter $w=0.1$ and three positive benchmark values of the non-conformal coupling index $n=(0.25,2,3)$. The different colors in each figure correspond to three representative values of the number of post-inflationary $e$-folds $N_{\rm reh}=(5,10,15)$. The solid lines represent the actual mode-matched electromagnetic spectra whereas, for comparison, the dashed lines represent the inflationary spectra redshifted with the standard $(a_I/a_{\rm reh})^4$ dilution factor for the electromagnetic energy density. In this branch of $n$, the post-inflationary PMF spectra are seen to retain their leading inflationary envelope slope for $k\ll k_I$, whereas the PEF spectra exhibit altered scale-dependence as a function of $n$ and are typically amplified compared to their inflationary baseline.}
    \label{fig:w0p1positiven}
\end{figure}

In Fig. \ref{fig:w0p1positiven}, the PMF and PEF spectra at the end of reheating have been depicted side by side for $w=0.1$ and the three positive benchmark values of $n$. In the first row ($n=0.25$), the PMF spectrum traces its original inflationary shape on both subhorizon and superhorizon scales with magnetic spectral index $\tilde{n}_B=n_B=7/2$, which is expected based on the earlier asymptotic analysis for $n>0$ in Sec. \ref{subsec:subhor} and \ref{subsec:superhor}. On the other hand, although the inflationary PEF spectrum has electric spectral index $n_E=9/2$. the mode-matched PEF spectrum at the end of reheating has effective spectral indices $\tilde{n}_E=7/2$ and $\tilde{n}_E=11/2$ on subhorizon and superhorizon scales respectively, with the latter gradually asymptoting to the inflationary baseline spectrum on deep superhorizon scales. In the second row ($n=2$), the magnetic spectrum has a scale-invariant leading envelope at $k\ll k_I$, with oscillations on subhorizon scales and finite-$y$ corrections near $k_I$. On the other hand, the mode-matched PEF spectrum deviates from its inflationary shape by becoming scale-invariant with $\tilde{n}_E=0$ on subhorizon scales, and reverts to its inflationary scale-dependence with $\tilde{n}_E=n_E=2$ on superhorizon scales. Thus, the power in the PEF sector during the post-inflationary epoch is actually larger in this case than what would be naively estimated if no mode-matching were done for the gauge field. Finally, in the third row ($n=3$), the red-tilted PMF spectrum once again traces its inflationary shape across all scales of interest and rises towards large scales with $\tilde{n}_B=n_B=-2$. This leads to the well-known issue of large magnetic backreaction in the infrared regime. In contrast, the PEF spectrum on subhorizon scales departs from its scale-invariant inflationary profile by taking the value $\tilde{n}_E=-2$, whereas scale-invariance is restored on superhorizon scales once it saturates the subhorizon growth and starts tracing the inflationary shape with $\tilde{n}_E=n_E=0$. Similar to the previous case, this leads to larger power in the PEF sector by the end of reheating than what is expected without mode-matching.

\begin{figure}[!htbp]
    \centering
    {\benchmarkplot{B}{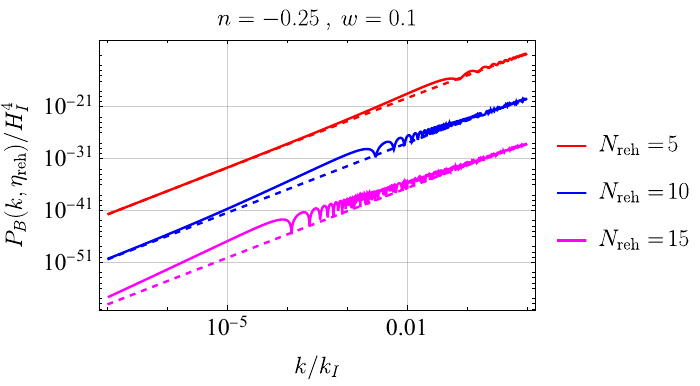}}
    {\benchmarkplot{E}{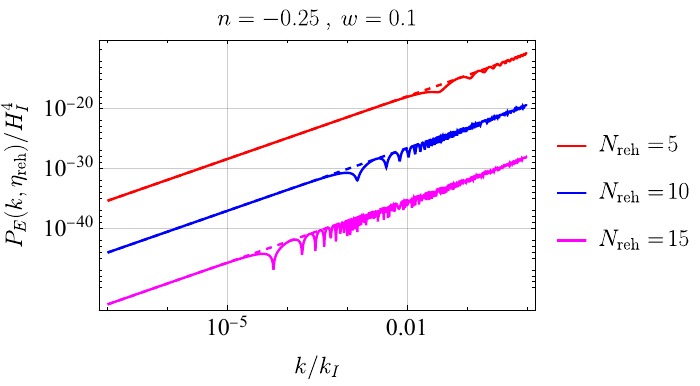}}
    \quad
    {\benchmarkplot{B}{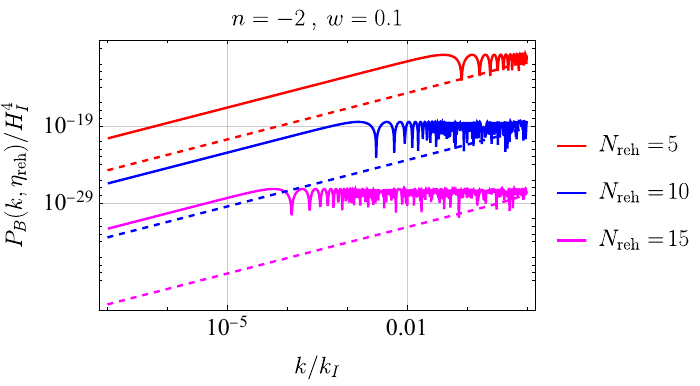}}
    {\benchmarkplot{E}{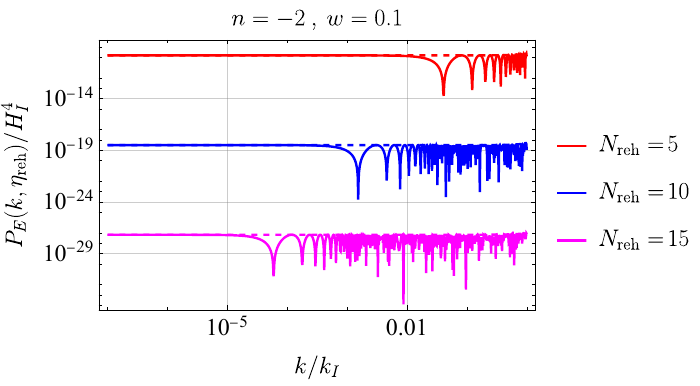}}
    \quad
    {\benchmarkplot{B}{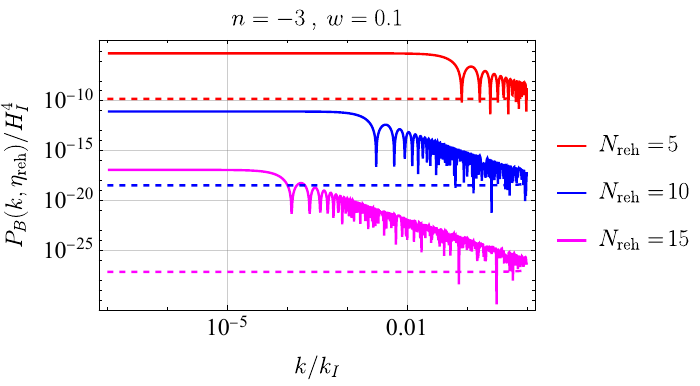}}
    {\benchmarkplot{E}{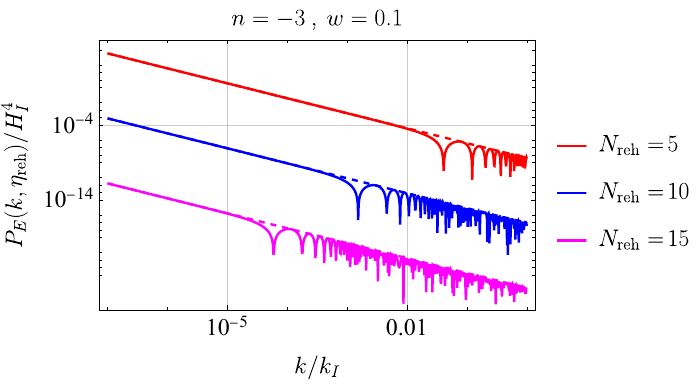}}
    \caption{Numerically evaluated profiles of the dimensionless magnetic (left column) and electric (right column) power spectra at the end of reheating $\eta=\eta_{\rm reh}$ shown for the background EoS parameter $w=0.1$ and three negative benchmark values of the non-conformal coupling index $n=(-0.25,-2,-3)$. The different colors in each figure correspond to three representative values of the number of post-inflationary $e$-folds $N_{\rm reh}=(5,10,15)$. The solid lines represent the actual mode-matched electromagnetic spectra whereas, for comparison, the dashed lines represent the inflationary spectra redshifted with the standard $(a_I/a_{\rm reh})^4$ dilution factor for the electromagnetic energy density. In this branch of $n$, the post-inflationary PEF spectra are seen to retain their leading inflationary envelope slope for $k\ll k_I$, whereas the PMF spectra exhibit altered scale-dependence as a function of $n$ and are typically amplified compared to their inflationary baseline.}
    \label{fig:w0p1negativen}
\end{figure}

In Fig. \ref{fig:w0p1negativen}, a similar illustration has been made for the three benchmark values chosen from the negative branch of $n$. A row-by-row comparison with the results of Fig. \ref{fig:w0p1positiven} helps visualize the symmetry between the magnetic and electric sectors under $n\to-n$, as mentioned earlier. The asymptotic analysis for the branch $n<0$ indicates that the mode-matched PEF spectrum should evolve with its original inflationary scale-dependence, which is indeed borne out by the column on the right-hand side for all the values of $n$. In contrast, for $n=-0.25$, the PMF spectrum is slightly less blue-tilted on subhorizon scales (with $\tilde{n}_B=7/2$) compared to the inflationary baseline $n_B=9/2$; on superhorizon scales the magnetic slope is $11/2$ where the converted contribution dominates, and returns to $9/2$ in the strict infrared. For $n=-2$, the PMF spectrum is scale-invariant with $\tilde{n}_B=0$ across the subhorizon domain, and reverts to tracing its blue-tilted inflationary template with $\tilde{n}_B=n_B=2$ once it enters the superhorizon domain. For $n=-3$, the inflationary PMF spectrum is scale-invariant with $n_B=0$, whereas the post-inflationary PMF spectrum is visibly red-tilted on subhorizon scales with $\tilde{n}_B=-2$. In the superhorizon regime, scale-invariance is restored with $\tilde{n}_B=0$, where the magnetic spectrum approaches its superhorizon plateau. However, for $n=-3$, the PEF spectrum shows infrared divergence, which leads to the well-known issue of large electric backreaction on the background.

\begin{figure}[!htbp]
    \centering
    {\benchmarkplot{B}{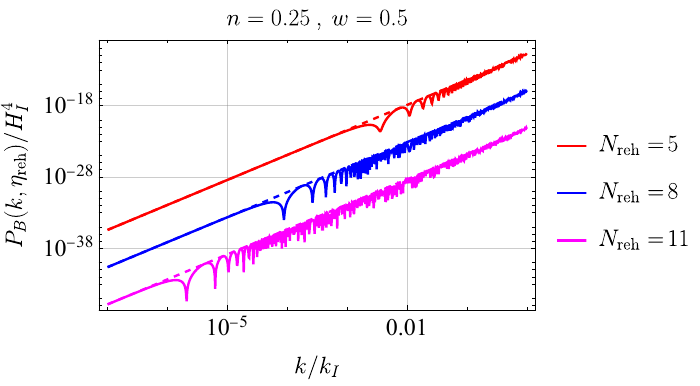}}
    {\benchmarkplot{E}{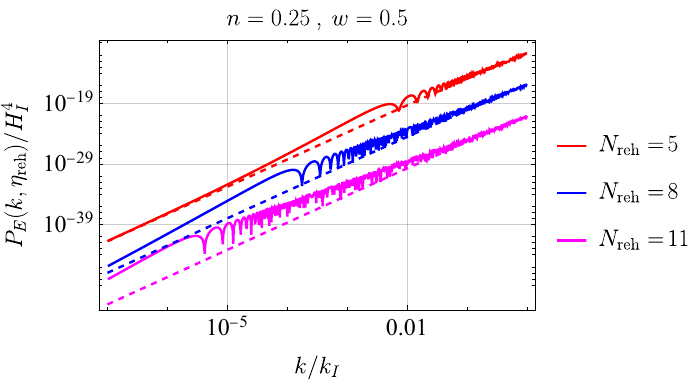}}
    \quad
    {\benchmarkplot{B}{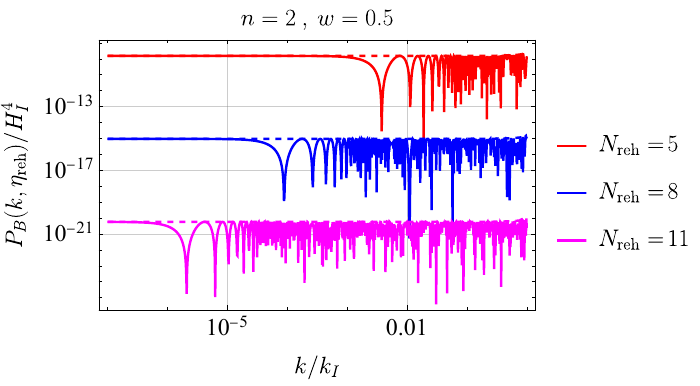}}
    {\benchmarkplot{E}{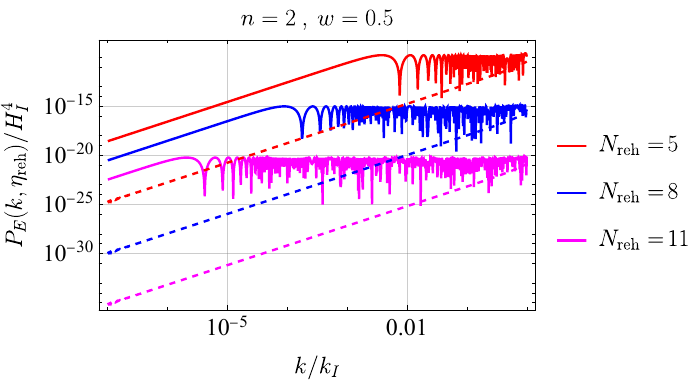}}
    \quad
    {\benchmarkplot{B}{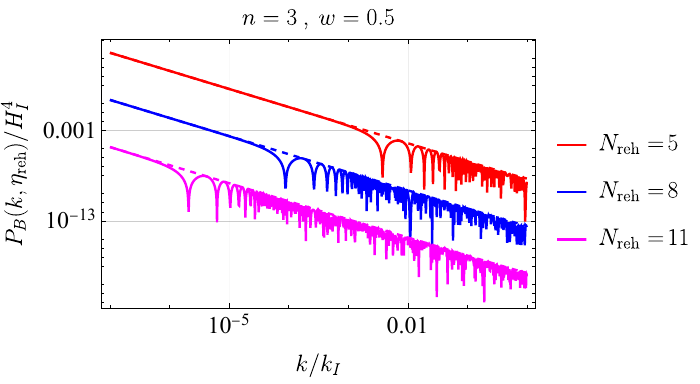}}
    {\benchmarkplot{E}{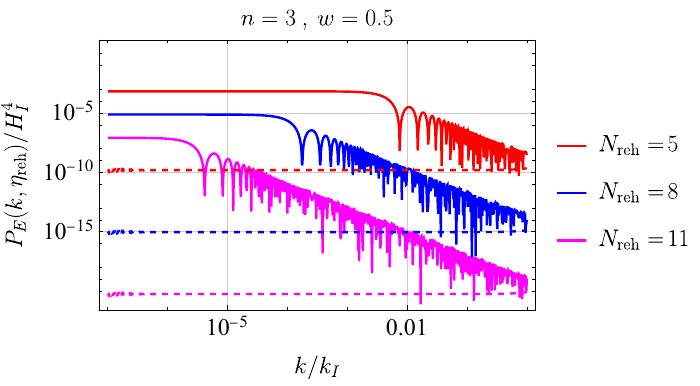}}
    \caption{Numerically evaluated profiles of the dimensionless magnetic (left column) and electric (right column) power spectra at the end of reheating $\eta=\eta_{\rm reh}$ shown for the background EoS parameter $w=0.5$ and three positive benchmark values of the non-conformal coupling index $n=(0.25,2,3)$. The different colors in each figure correspond to three representative values of the number of post-inflationary $e$-folds $N_{\rm reh}=(5,8,11)$. The solid lines represent the actual mode-matched electromagnetic spectra whereas, for comparison, the dashed lines represent the inflationary spectra redshifted with the standard $(a_I/a_{\rm reh})^4$ dilution factor for the electromagnetic energy density. In this branch of $n$, the magnetic envelopes retain their inflationary tilt, whereas the electric spectra exhibit altered scale dependence as a function of $n$ and are typically amplified compared to their inflationary baseline.}
    \label{fig:w0p5positiven}
\end{figure}

\begin{figure}[!htbp]
    \centering
    {\benchmarkplot{B}{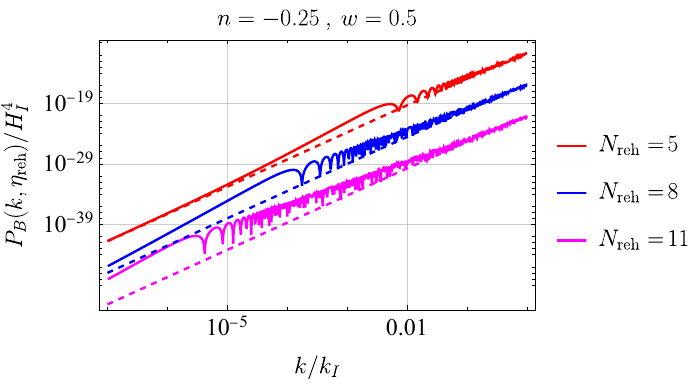}}
    {\benchmarkplot{E}{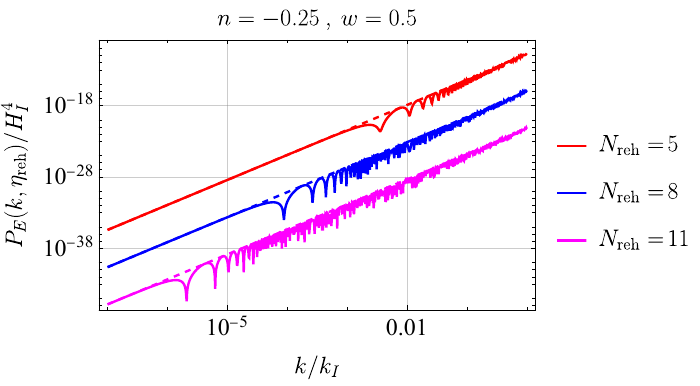}}
    \quad
    {\benchmarkplot{B}{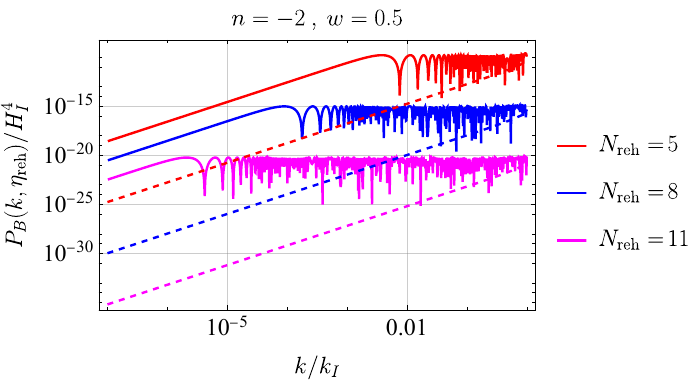}}
    {\benchmarkplot{E}{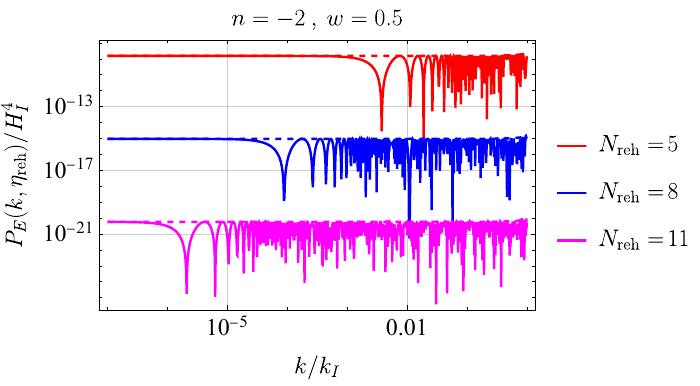}}
    \quad
    {\benchmarkplot{B}{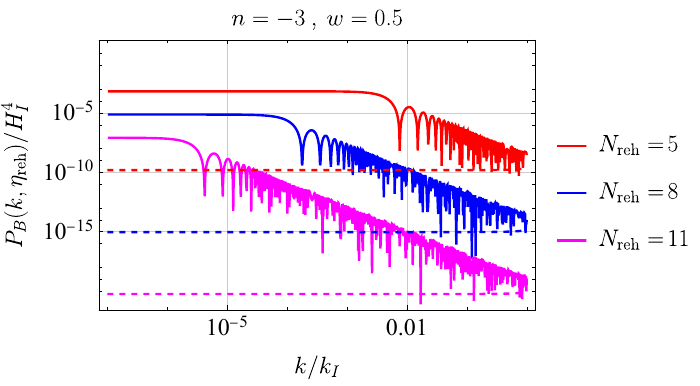}}
    {\benchmarkplot{E}{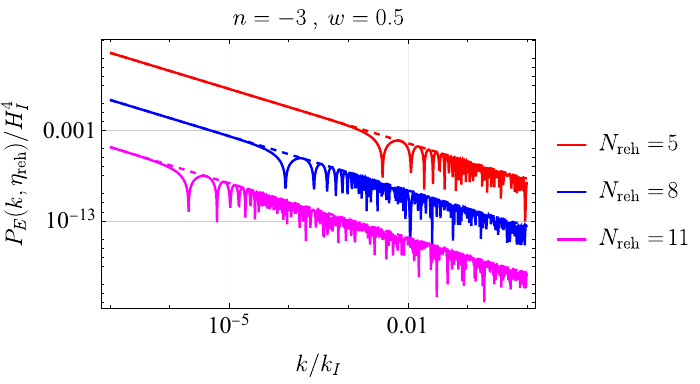}}
    \caption{Numerically evaluated profiles of the dimensionless magnetic (left column) and electric (right column) power spectra at the end of reheating $\eta=\eta_{\rm reh}$ shown for the background EoS parameter $w=0.5$ and three negative benchmark values of the non-conformal coupling index $n=(-0.25,-2,-3)$. The different colors in each figure correspond to three representative values of the number of post-inflationary $e$-folds $N_{\rm reh}=(5,8,11)$. The solid lines represent the actual mode-matched electromagnetic spectra whereas, for comparison, the dashed lines represent the inflationary spectra redshifted with the standard $(a_I/a_{\rm reh})^4$ dilution factor for the electromagnetic energy density. In this branch of $n$, the post-inflationary PEF spectra are seen to retain their leading inflationary envelope slope for $k\ll k_I$, whereas the PMF spectra exhibit altered scale-dependence as a function of $n$ and are typically amplified compared to their inflationary baseline.}
    \label{fig:w0p5negativen}
\end{figure}

\begin{figure}[!htbp]
    \centering
    {\benchmarkplot{B}{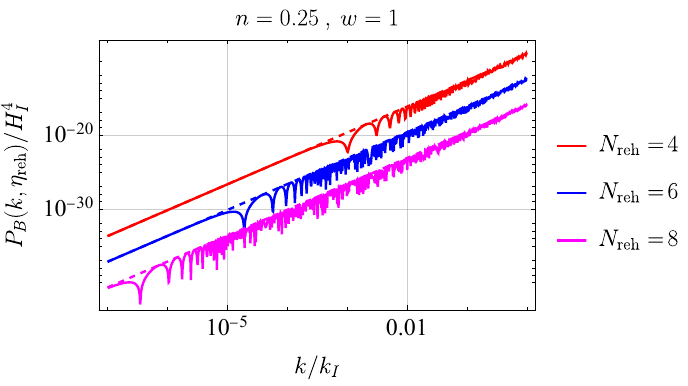}}
    {\benchmarkplot{E}{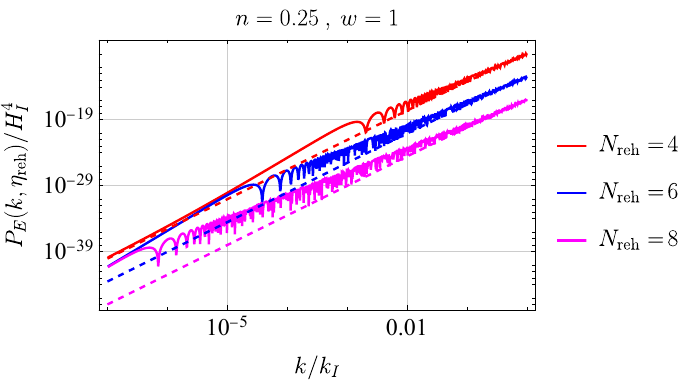}}
    \quad
    {\benchmarkplot{B}{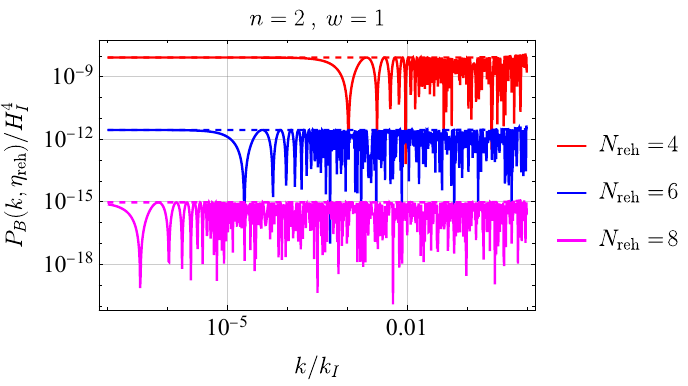}}
    {\benchmarkplot{E}{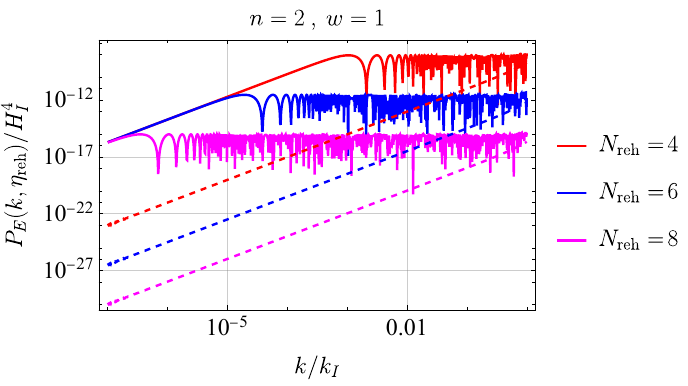}}
    \quad
    {\benchmarkplot{B}{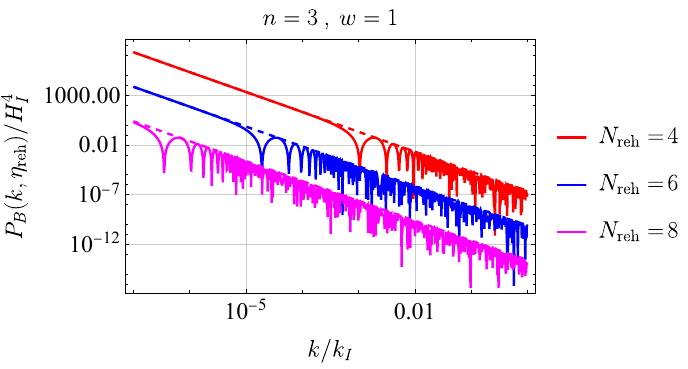}}
    {\benchmarkplot{E}{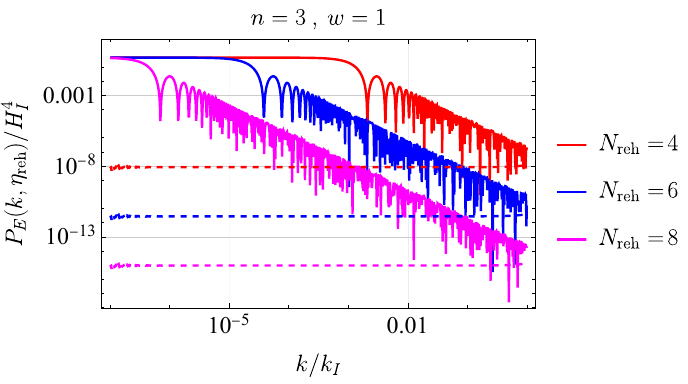}}
    \caption{Numerically evaluated profiles of the dimensionless magnetic (left column) and electric (right column) power spectra at the end of reheating $\eta=\eta_{\rm reh}$ shown for the background EoS parameter $w=1.0$ and three positive benchmark values of the non-conformal coupling index $n=(0.25,2,3)$. The different colors in each figure correspond to three representative values of the number of post-inflationary $e$-folds $N_{\rm reh}=(4,6,8)$. The solid lines represent the actual mode-matched electromagnetic spectra whereas, for comparison, the dashed lines represent the inflationary spectra redshifted with the standard $(a_I/a_{\rm reh})^4$ dilution factor for the electromagnetic energy density. In this branch of $n$, the post-inflationary PMF spectra are seen to retain their leading inflationary envelope slope for $k\ll k_I$, whereas the PEF spectra exhibit altered scale-dependence as a function of $n$ and are typically amplified compared to their inflationary baseline.}
    \label{fig:w1positiven}
\end{figure}

\begin{figure}[!htbp]
    \centering
    {\benchmarkplot{B}{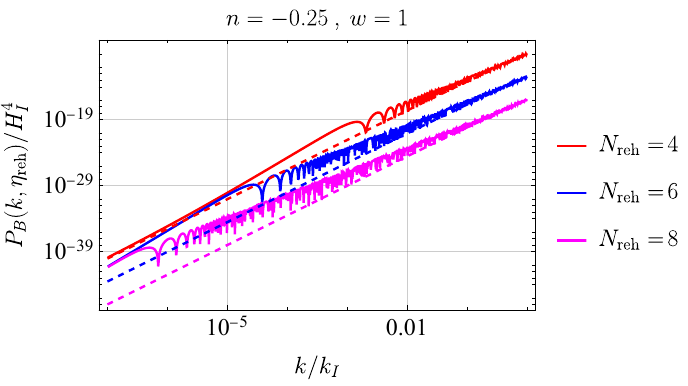}}
    {\benchmarkplot{E}{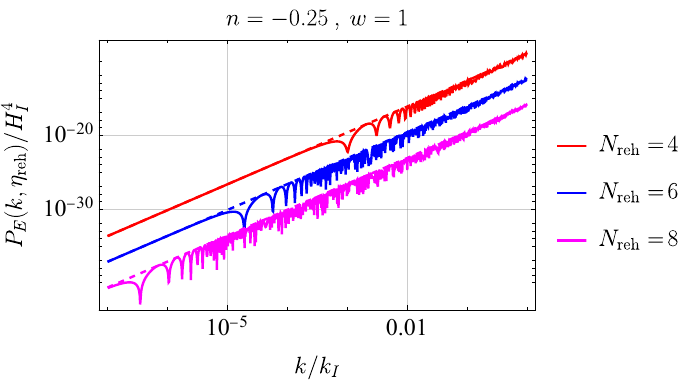}}
    \quad
    {\benchmarkplot{B}{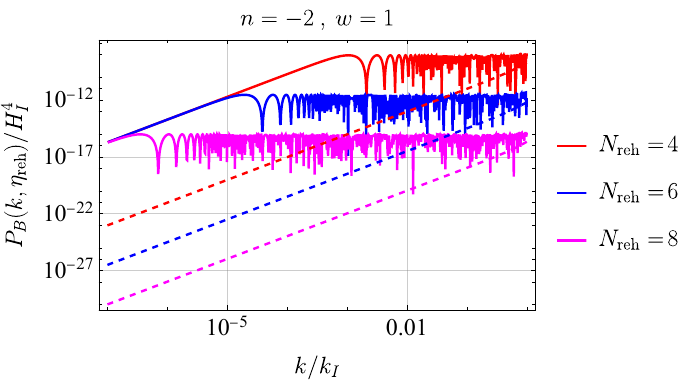}}
    {\benchmarkplot{E}{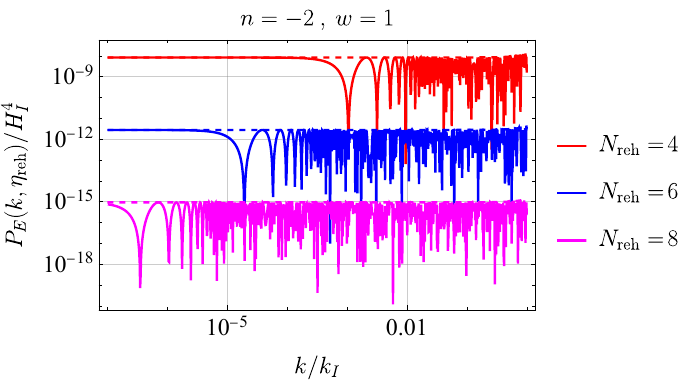}}
    \quad
    {\benchmarkplot{B}{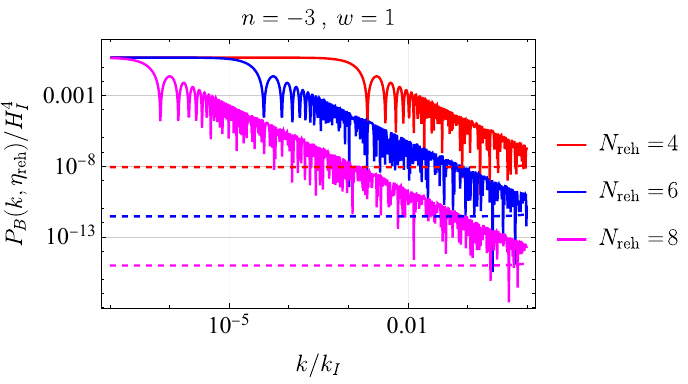}}
    {\benchmarkplot{E}{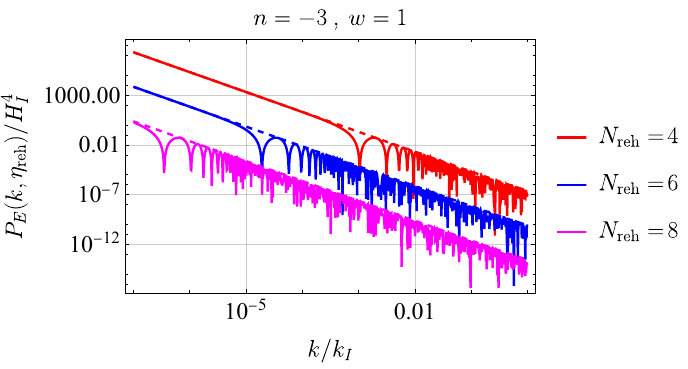}}
    \caption{Numerically evaluated profiles of the dimensionless magnetic (left column) and electric (right column) power spectra at the end of reheating $\eta=\eta_{\rm reh}$ shown for the background EoS parameter $w=1.0$ and three negative benchmark values of the non-conformal coupling index $n=(-0.25,-2,-3)$. The different colors in each figure correspond to three representative values of the number of post-inflationary $e$-folds $N_{\rm reh}=(4,6,8)$. The solid lines represent the actual mode-matched electromagnetic spectra whereas, for comparison, the dashed lines represent the inflationary spectra redshifted with the standard $(a_I/a_{\rm reh})^4$ dilution factor for the electromagnetic energy density. In this branch of $n$, the post-inflationary PEF spectra are seen to retain their leading inflationary envelope slope for $k\ll k_I$, whereas the PMF spectra exhibit altered scale-dependence as a function of $n$ and are typically amplified compared to their inflationary baseline.}
    \label{fig:w1negativen}
\end{figure}

In Figs. \ref{fig:w0p5positiven} and \ref{fig:w0p5negativen}, similar expositions have been made for a comparatively stiffer post-inflationary background characterized by $w=0.5$. The essential features depending on the variation of $n$ remain the same as in Figs. \ref{fig:w0p1positiven} and \ref{fig:w0p1negativen}. However, an important difference lies in the relative separation between the saturated magnitudes of the superhorizon spectra for different $e$-fold values in a background with $w=0.5$, compared to what they were earlier in a background with $w=0.1$. For $n>1/2$, the dependence of the superhorizon PEF spectra on the duration of the post-inflationary epoch appears through the coefficient $(a_I/a_{\rm reh})^4y_{\rm reh}^{-2}$ according to Eq. \eqref{eq:superhorEalphagtr1}. For $n<-1/2$, the same thing happens for the superhorizon PMF spectrum as seen in Eq. \eqref{eq:superhorBalphaless0}. Clearly, one has $(a_I/a_{\rm reh})^4=e^{-4N_{\rm reh}}$, whereas the Hubble parameters at the beginning and at the end of the $w$-dominated era are connected by $H_{\rm reh}=H_Ie^{-3(1+w)N_{\rm reh}/2}$ via the background Friedmann equation. Together, these two sets of relations can be used to compute
\begin{equation}
    y_{\rm reh}=\dfrac{k_{\rm reh}}{k_I}=\dfrac{a_{\rm reh}H_{\rm reh}}{a_IH_I}=e^{-(1+3w)N_{\rm reh}/2}\:,
\end{equation}
which, in turn, leads to
\begin{equation}
    \left(\dfrac{a_I}{a_{\rm reh}}\right)^4\dfrac{1}{y_{\rm reh}^2}=e^{3(w-1)N_{\rm reh}}\:.
\end{equation}
In this work, we have assumed the possible range of the EoS parameter to be $0\leq w\leq1$. Thus, for a set of given values for the duration of the post-inflationary era expressed in terms of $N_{\rm reh}$, the relative separation among the saturated superhorizon spectra is largest for the smallest values of $w$ that lie close to zero, and keeps diminishing monotonically as $w$ approaches unity. In the kination-like limit $w=1$, the leading long-gap factor equals unity. Consequently the converted part of the relevant superhorizon spectra approaches the same normalization for the different $N_{\rm reh}$ benchmarks. This cancellation is not a statement about the full spectra at finite duration. Figs.~\ref{fig:w1positiven} and~\ref{fig:w1negativen} illustrate this trend where the curves reach $k\ll k_{\rm reh}$. The $N_{\rm reh}=8$ curves start close to the turnover and do not span a deep-superhorizon plateau.

Before wrapping this section up, a few comments are in order about the conservation of the total electromagnetic energy, which must be ensured according to Eq. \eqref{eq:totenergycons} for all the cases that have been studied numerically in this section. At each $k$, Eq.~\eqref{eq:totenergycons} requires the sum of the matched magnetic and electric powers to equal the redshifted inflationary sum. The rapidly oscillating portions of Figs.~\ref{fig:w0p1positiven}--\ref{fig:w1negativen} should be read as showing the range of power, not individual peaks and troughs.

The exchange seen in the paired figures follows directly from Eqs.~\eqref{eq:pbgenform} and~\eqref{eq:pegenform}. The change $n\to-n$ sends $\alpha\to1-\alpha$. By $H_{-\nu}^{(1)}(y)=e^{i\pi\nu}H_\nu^{(1)}(y)$ for real $y>0$, the pair $(h,g)$ is mapped to $(g,-h)$ up to a common phase. At fixed background and $k$, this interchanges the two full lossless powers, including their interference terms. The subsequent conducting evolution in Sec.~\ref{sec:postreh} does not have this exchange symmetry.

\section{Post-reheating evolution of electromagnetic spectra}
\label{sec:postreh}

The low-conductivity epoch considered in Sec.~\ref{sec:modematch} is only a
transient stage. Once reheating has efficiently populated the Universe with
charged particles and these particles have thermalized, the background becomes
a highly conducting radiation plasma and one enters the standard radiation-dominated (RD) era. At this point, the electromagnetic evolution changes qualitatively. It is well-known that such a medium shorts out the electric field rapidly on physical timescales defined by the inverse physical conductivity, whereas the magnetic flux becomes approximately frozen into the plasma. From a cosmological standpoint, this implies swift decay of the PEF component and flux-freezing of the PMF component, with magnetic energy density evolving approximately as $a^{-4}$ on scales where the initial magnetic adjustment, diffusion, and later plasma processing are negligible.

In this section, we rigorously demonstrate this familiar physical picture directly at the level of the mode-matching developed in the earlier sections. This is useful for two reasons. Firstly, it connects the electromagnetic spectra at $\eta=\eta_{\rm reh}$ to their subsequent evolution during RD. And secondly, it identifies the conditions under which the conducting plasma retains the scale-dependent modifications on the magnetic spectrum imprinted during the preceding low-conductivity interval.

During RD, we take the electromagnetic coupling to be standard, $f=1$, and model the finite conductivity of the plasma by a constant comoving parameter $\sigma$:
\begin{equation}
    A_k''+\sigma A_k'+k^2A_k=0\:.
    \label{eq:conducting_mode_equation}
\end{equation}
Here a constant $\sigma=a\sigma_{\rm phys}$ is clearly an idealization. In a realistic reheating scenario, the conductivity would grow continuously as charged particles are produced, scatter, and approach local thermal equilibrium. In an adiabatic relativistic plasma with fixed particle content and slowly varying couplings, $\sigma_{\rm phys}$ scales approximately as the temperature~\cite{Ahonen:1996nq,Baym:1997gq}. Since $aT$ is then approximately constant, so is $a\sigma_{\rm phys}$. This toy model captures the essential evolution of the overdamped solution, characteristic of a plasma whose conductivity is large compared with the wavenumbers of interest. Note that the sudden switch to this conducting regime is a separate idealization. 

The general radiation-era solution can be written as
\begin{equation}
    A_k(\eta) = d_1(k)f_{1k}(\eta) + d_2(k)f_{2k}(\eta)\:,
    \label{eq:conducting_general_solution}
\end{equation}
where, for $\sigma>2k$, we set $\omega_k=\sqrt{\sigma^2/4-k^2}$ and $\tau=\eta-\eta_{\rm reh}$. The two linearly independent modes of Eq.~\eqref{eq:conducting_mode_equation} are
\begin{equation}
    f_{1k}(\eta) = \exp\left[-\left(\frac{\sigma}{2}+\omega_k\right)\tau\right]\:,
    \label{eq:conducting_solution_one}
\end{equation}
and
\begin{equation}
    f_{2k}(\eta) = \exp\left[-\left(\frac{\sigma}{2}-\omega_k\right)\tau
    \right]\:.
    \label{eq:conducting_solution_two}
\end{equation}
As before, the coefficients $d_1(k)$ and $d_2(k)$ are fixed by continuity of the mode-function and its derivative at the transition, \textit{i.e.,}
\begin{equation}
    A_k(\eta_{\rm reh}^{-}) =
    A_k(\eta_{\rm reh}^{+})\:,
    \qquad
    A_k'(\eta_{\rm reh}^{-})  =
    A_k'(\eta_{\rm reh}^{+})\:.
    \label{eq:reheating_matching_conditions}
\end{equation}
Thus, the complete post-inflationary history remains encoded in the initial
data $A_k(\eta_{\rm reh})$ and $A_k'(\eta_{\rm reh})$ supplied by the
mode-matched low-conductivity solution.

For brevity, write $A_{\rm r}=A_k(\eta_{\rm reh})$,
$V_{\rm r}=A_k'(\eta_{\rm reh})$, and $Q_{\rm r}=\operatorname{Re}(A_{\rm r}V_{\rm r}^*)$.
Since both modes equal unity at reheating, the matching gives
\begin{equation*}
 d_1=-\frac{V_{\rm r}+(\sigma/2-\omega_k)A_{\rm r}}{2\omega_k},\qquad
 d_2=\frac{V_{\rm r}+(\sigma/2+\omega_k)A_{\rm r}}{2\omega_k}.
\end{equation*}
For each overdamped mode ($\sigma>2k$), the electromagnetic power spectra take the following forms:
\begin{align}
    \frac{2\pi^2a^4}{k^5}P_B(k,\eta)&=
    \frac{f_{1k}^2}{4\omega_k^2}
    \left\{\left(\frac{\sigma}{2}-\omega_k\right)^2|A_{\rm r}|^2
           +|V_{\rm r}|^2+(\sigma-2\omega_k)Q_{\rm r}\right\}
    \nonumber\\
    &+\frac{f_{2k}^2}{4\omega_k^2}
    \left\{\left(\frac{\sigma}{2}+\omega_k\right)^2|A_{\rm r}|^2
           +|V_{\rm r}|^2+(\sigma+2\omega_k)Q_{\rm r}\right\}
    \nonumber\\
    &-\frac{f_{1k}f_{2k}}{2\omega_k^2}
    \left\{|V_{\rm r}|^2+k^2|A_{\rm r}|^2+\sigma Q_{\rm r}\right\}
    ,
    \label{eq:pblargecond}
\end{align}
\begin{align}
    \frac{2\pi^2a^4}{k^3}P_E(k,\eta)&=
    \frac{(\sigma/2+\omega_k)^2f_{1k}^2}{4\omega_k^2}
    \left\{\left(\frac{\sigma}{2}-\omega_k\right)^2|A_{\rm r}|^2
           +|V_{\rm r}|^2+(\sigma-2\omega_k)Q_{\rm r}\right\}
    \nonumber\\
    &+\frac{(\sigma/2-\omega_k)^2f_{2k}^2}{4\omega_k^2}
    \left\{\left(\frac{\sigma}{2}+\omega_k\right)^2|A_{\rm r}|^2
           +|V_{\rm r}|^2+(\sigma+2\omega_k)Q_{\rm r}\right\}
    \nonumber\\
    &-\frac{k^2f_{1k}f_{2k}}{2\omega_k^2}
    \left\{|V_{\rm r}|^2+k^2|A_{\rm r}|^2+\sigma Q_{\rm r}\right\}
    .
    \label{eq:pelargecond}
\end{align}
In each expression the three lines give the fast mode, the slow mode, and their interference, respectively. At reheating, $f_{1k}=f_{2k}=1$ and the spectra recover their input values.

Although these exact expressions are useful for a given finite conductivity, their physical content becomes particularly transparent in the high-conductivity
limit, \textit{i.e.,} we take $\sigma\gg k$. We expand the coefficients in Eq.~\eqref{eq:pblargecond} in powers of $\sigma^{-1}$ but retain the exact exponentials $f_{1k}$ and $f_{2k}$, so as not to discard diffusion on long timescales. This yields
\begin{align}
    \frac{2\pi^2a^4}{k^5}P_B(k,\eta)&=
       f_{2k}^2|A_{\rm r}|^2
       +\frac{2f_{2k}(f_{2k}-f_{1k})}{\sigma}\,Q_{\rm r}
       \nonumber\\
       &+\frac{(f_{2k}-f_{1k})^2}{\sigma^2}|V_{\rm r}|^2
       +\frac{2k^2f_{2k}(f_{2k}-f_{1k})}{\sigma^2}|A_{\rm r}|^2
       +O(\sigma^{-3}).
    \label{eq:high_conductivity_magnetic_expansion}
\end{align}
The fast mode decays at a rate $\sigma/2+\omega_k\simeq\sigma$, whereas the slow mode decays at $\sigma/2-\omega_k\simeq k^2/\sigma$.
Thus, for $\sigma^{-1}\ll\tau\ll\sigma/k^2$, the fast transient has decayed but magnetic diffusion is still negligible. If the initial adjustment is also small, $|V_{\rm r}|/\sigma\ll|A_{\rm r}|$, it follows that
\begin{equation}
    P_B(k,\eta)
    \simeq
    \left(
    \frac{a_{\rm reh}}{a(\eta)}
    \right)^4
    P_B(k,\eta_{\rm reh}).
    \label{eq:magnetic_flux_freezing}
\end{equation}
This is the usual flux-freezing result. In this limit, the comoving magnetic field is approximately constant, so the radiation plasma preserves, rather than produces, the spectral modifications imprinted during the preceding gap. Extrapolation to the present also assumes negligible subsequent magnetic diffusion and magnetohydrodynamic processing.

On the other hand, the corresponding high-conductivity expansion of the electric spectrum is
\begin{align}
    \frac{2\pi^2a^4}{k^3}P_E(k,\eta)&=
       f_{1k}^2|V_{\rm r}|^2
       +\frac{2k^2f_{1k}(f_{1k}-f_{2k})}{\sigma}\,Q_{\rm r}
       \nonumber\\
       &+\frac{k^4(f_{1k}-f_{2k})^2}{\sigma^2}|A_{\rm r}|^2
       +\frac{2k^2f_{1k}(f_{1k}-f_{2k})}{\sigma^2}|V_{\rm r}|^2
       +O(\sigma^{-3}).
    \label{eq:high_conductivity_electric_expansion}
\end{align}
The initial electric power decays rapidly, as $f_{1k}^2\simeq e^{-2\sigma\tau}$ on the transient timescale. Once the fast contribution to $A_k'$ is negligible compared with that of the slow mode, the surviving mode obeys $A_k'=-(\sigma/2-\omega_k)A_k$ to leading order. Hence
\begin{equation}
    \frac{P_E(k,\eta)}{P_B(k,\eta)}
       \simeq \frac{(\sigma/2-\omega_k)^2}{k^2}
       \simeq \frac{k^2}{\sigma^2}\ll1\:.
    \label{eq:electric_shorting}
\end{equation}
The electric spectrum therefore does not survive as an independent late-time component. At finite conductivity a small residual accompanies the slow magnetic mode; both ultimately decay by diffusion.

\section{Implications for late-time PMF strength estimates}
\label{sec:late_time_pmf}

The results of the preceding sections have a direct implication for estimates
of primordial magnetic fields at late times. Once the Universe enters the
highly conducting radiation-dominated era, the electric field is rapidly
damped, whereas the magnetic spectrum is flux frozen. Consequently, the
magnetic spectrum at the end of the low-conductivity post-inflationary epoch
provides the initial condition for its subsequent cosmological evolution.
Where the conditions of Eq.~\eqref{eq:magnetic_flux_freezing} apply, the magnetic imprint survives apart from $a^{-4}$ dilution. For $n<-1/2$, let $G_0$ denote the long-wavelength ratio of the magnetic-field amplitude at reheating to that obtained by redshifting the inflationary field alone. Its square is the magnetic-power enhancement. As derived in Eq.~\eqref{eq:long_wavelength_enhancement}, $G_0=1+2|\alpha|\beta(y_{\rm reh}^{-1}-1)$. In this limit, the initial-adjustment condition is $2|\alpha|k_I/(\sigma G_0)\ll1$ in the constant-conductivity model. Table~\ref{tab:late_time_inputs} separates the origin of the enhancement from its subsequent preservation.

\begin{table}[!htbp]
\centering
\caption{From inflationary initial data to late-time magnetic power. The first two stages set the magnetic spectrum at reheating; the third propagates it where the conditions of Eq.~\eqref{eq:magnetic_flux_freezing} hold and subsequent plasma processing is negligible.}
\label{tab:late_time_inputs}
\begin{tabular}{@{}p{0.22\linewidth}p{0.30\linewidth}p{0.40\linewidth}@{}}
\toprule
Epoch & Physical input & Consequence for the magnetic field \\
\midrule
End of inflation (Sec.~\ref{sec:inflationary_electrodynamics}) &
The coupling $n$ sets $A_k$ and $A'_k$ at $\eta_I$. &
The initial spectra fix the available power; their amplitudes alone do not fix the transfer without the relative phase. \\[3pt]
Conductivity gap (Sec.~\ref{sec:modematch}) &
$\sigma\simeq0$; $w$ and $N_{\rm reh}$ set the duration and re-entry scale. &
Electric and magnetic power mix. For $n<-1/2$, conversion from the initially stronger electric sector can enhance $P_B(k,\eta_{\rm reh})$. \\[3pt]
Conducting era (Sec.~\ref{sec:postreh}) &
A conducting plasma damps the electric transient; magnetic flux is approximately frozen. &
$P_B(k,\eta)\simeq (a_{\rm reh}/a)^4 P_B(k,\eta_{\rm reh})$. This dilution preserves the earlier enhancement relative to the redshift-only estimate; it does not generate it. \\
\bottomrule
\end{tabular}
\end{table}

For the Ratra-type magnetogenesis model considered in this work, the results of Sec. \ref{subsec:subhor} and \ref{subsec:superhor} indicate that the most significant large-scale modification of the magnetic spectrum occurs in the branch
\begin{equation}
    n<-\frac12\:,
    \qquad
    \alpha=n+\frac12<0\:.
\end{equation}
In this parameter range, the electric spectrum is dominant at the end of
inflation, and the low-conductivity post-inflationary evolution transfers part
of this electric energy into the magnetic sector. As shown in Sec.~\ref{subsec:superhor}, the resulting magnetic enhancement saturates on
scales that remain superhorizon until reheating, $ k\ll k_{\rm reh}$.

For $\alpha<0$, $g/h\simeq 2\alpha/y$ as $y\to0$. In Eq.~\eqref{eq:pbgenform}, $\cos(\phi/2)\to1$ and $\sin(\phi/2)\simeq\beta y(y_{\rm reh}^{-1}-1)$. Keeping both the initial and converted magnetic amplitudes and then applying Eq.~\eqref{eq:magnetic_flux_freezing} gives
\begin{align}
    P_B(k,\eta)&\simeq \left[\frac{a_I}{a(\eta)}\right]^4
         G_0^2 P_B^{(I)}(k), \qquad k\ll k_{\rm reh},\label{eq:pbestimate}\\
    G_0&=1+2|\alpha|\beta\bigl(y_{\rm reh}^{-1}-1\bigr)\:.
    \label{eq:long_wavelength_enhancement}
\end{align}
This is the leading long-wavelength transfer at fixed $\alpha<0$ and fixed reheating history, not the full spectrum at arbitrary $k$. For instantaneous reheating it gives $G_0=1$. For a long gap and a conversion-dominated amplitude it reduces to $G_0\simeq 2|\alpha|\beta/y_{\rm reh}$, as in Eq.~\eqref{eq:superhorBalphaless0}.

The variance of the physical magnetic field smoothed on comoving scale $\lambda$ is
\begin{equation}
    B_\lambda^2(\eta)=2\int_{k_{\rm min}}^\infty d\ln k\, W(k,\lambda)P_B(k,\eta)\;,
    \label{eq:pmftopbrel}
\end{equation}
where $W$ is the squared modulus of the smoothing filter and the factor of two sums the two transverse polarizations of Eq.~\eqref{eq:pb}. The infrared cutoff $k_{\rm min}$ can represent the smallest amplified wavenumber in a finite inflationary history. It is essential for an absolute variance when $P_B$ is scale invariant or red in the infrared and $W(0,\lambda)=1$. This is because a smoothing mechanism can suppresses ultraviolet power but it does not remove an infrared divergence.

If the magnetic-field enhancement is approximately constant and equal to $G_0$ over the modes that dominate the smoothing integral, then $G_0$ can be taken outside it. Defining $\widetilde B_\lambda$ using the redshifted inflationary spectrum with the same window and cutoff, we obtain
\begin{equation}
    \frac{B_\lambda}{\widetilde B_\lambda}\simeq G_0\:.
    \label{eq:pmf_strength_ratio}
\end{equation}
Note that although the overall Fourier and polarization conventions cancel in this ratio, they do not cancel in an absolute field estimate.

\begin{figure}[!htbp]
    \centering
    \includegraphics[width=0.82\columnwidth]{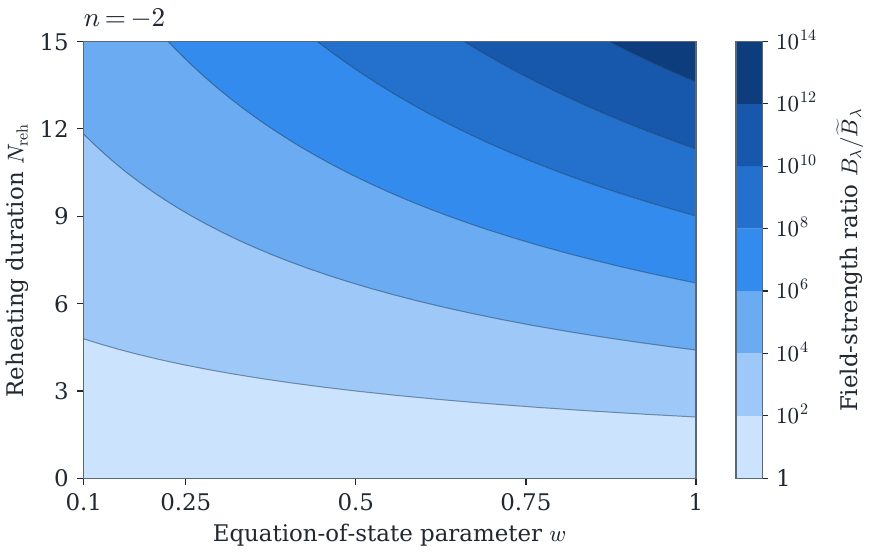}
    \caption{Long-wavelength enhancement of the smoothed magnetic field strength relative to redshift alone for $n=-2$. The logarithmic color scale is labeled with the field-strength ratio $B_\lambda/\widetilde B_\lambda\simeq G_0$ itself. The result assumes that the smoothing integral is dominated by $k\ll k_{\rm reh}$ and that subsequent magnetic evolution is in the flux-freezing limit. At $N_{\rm reh}=0$, the finite-duration transfer gives $G_0=1$.}
    \label{fig:pmfestimateratio}
\end{figure}

For $0\leq w\leq1$, $\beta=2/(1+3w)$ lies in $[1/2,2]$ and
\begin{equation}
    y_{\rm reh}^{-1}=\exp\!\left[(1+3w)N_{\rm reh}/2\right]\:.
    \label{eq:reheating_enhancement}
\end{equation}
Thus a longer gap can yield a large relative enhancement. At fixed smoothing scale, a longer gap also lowers $k_{\rm reh}$, so the long-wavelength condition must be checked rather than assumed. Figure~\ref{fig:pmfestimateratio} illustrates the large-scale limit for $n=-2$ ($\alpha=-3/2$), including the no-gap boundary.

The enhancement identified above does not by itself establish a viable model
of inflationary magnetogenesis. In particular, the branch $n<-2$ is associated
with a large electric component near the end of inflation, which can lead to
severe electromagnetic backreaction. The low-conductivity mode-matching
mechanism redistributes electromagnetic energy after inflation, but it does not remove inflationary backreaction. The electromagnetic component must also remain subdominant throughout the zero conductivity interval: for $w>1/3$ its fraction grows by $e^{(3w-1)N_{\rm reh}}$ in the assumed background. This caveat is visible, for example, in the electric spectra for
$n=-3$ shown in Figs.~\ref{fig:w0p1negativen}, \ref{fig:w0p5negativen}, and~\ref{fig:w1negativen}.

The case $n\simeq-3$ is nevertheless instructive. In this region, the
post-inflationary evolution can produce a magnetic spectrum that is nearly
scale invariant on sufficiently large scales $ k\ll k_{\rm reh}$
after a substantial enhancement over the interval $ k_{\rm reh}<k<k_I$. A nearly scale-invariant spectrum does not decrease rapidly toward the
infrared. It can therefore yield a substantially larger field strength on cosmological smoothing scales, such as $\lambda\sim1\;{\rm Mpc}$, than would be inferred from a calculation that neglects the low-conductivity post-inflationary stage.

Accordingly, a brief interval of negligible conductivity may significantly
alter the late-time amplitude and shape of an initially small primordial
magnetic field. For the $n\simeq-3$ branch, it could in principle move the predicted field closer to observationally relevant large-scale values.
However, this possibility remains conditional on resolving the strong electric
backreaction that affects the same branch. Extensions of inflationary
magnetogenesis designed to ameliorate strong coupling or electric
backreaction generally modify the inflationary gauge-field dynamics, and
their post-inflationary mode matching must therefore be studied separately.

The result obtained here should thus be regarded as a motivation for a broader
program: reliable late-time estimates of primordial magnetic fields require
both a consistent inflationary magnetogenesis mechanism and a physically
specified pre-radiation thermal history. The mode-matching effects identified
in this work show that the latter can substantially modify the former's
observable predictions.

Table~\ref{tab:full_summary} gives the matched magnetic and electric spectral indices and power ratios at $\eta_{\rm reh}$ for all four coupling ranges.

\begin{table}[p]
\centering
\caption{Mode-matched spectra at the end of reheating. In every ordered pair the magnetic index comes first: $(q_B,q_E)$ means $P_B\propto k^{q_B}$ and $P_E\propto k^{q_E}$. Changing $n$ to $-n$ exchanges the two spectra at fixed $k$ and background.}
\label{tab:full_summary}
\small
\setlength{\tabcolsep}{4pt}
\renewcommand{\arraystretch}{1.40}

\begin{tabular*}{\linewidth}{@{\extracolsep{\fill}}lccc@{}}
\toprule
\multicolumn{4}{@{}l}{\textbf{Spectral indices $(q_B,q_E)$}}\\
 & \textbf{Subhorizon} & \multicolumn{2}{c}{\textbf{Superhorizon}}\\[-2pt]
\cmidrule(lr){3-4}
Coupling & envelope & conversion dominates$^{a}$ & strict $k\to0$\\
\midrule
$n>1/2$      & $(4-2n,\,4-2n)$ & $(4-2n,\,6-2n)$ & $(4-2n,\,6-2n)$\\
$0<n<1/2$    & $(4-2n,\,4-2n)$ & $(4-2n,\,6-2n)$ & $(4-2n,\,4+2n)$\\
$-1/2<n<0$   & $(4+2n,\,4+2n)$ & $(6+2n,\,4+2n)$ & $(4-2n,\,4+2n)$\\
$n<-1/2$     & $(4+2n,\,4+2n)$ & $(6+2n,\,4+2n)$ & $(6+2n,\,4+2n)$\\
\bottomrule
\end{tabular*}

\smallskip
\begin{minipage}{\linewidth}\raggedright
$^{a}$Subhorizon means $k_{\rm reh}\ll k\ll k_I$; superhorizon means $k\ll k_{\rm reh}$. The middle column applies when the converted amplitude exceeds the weaker sector's initial amplitude by a large factor. The last column takes $k\to0$ at fixed reheating history. Its slopes equal the inflationary slopes, not necessarily the inflationary powers.
\end{minipage}

\bigskip
\begin{tabular*}{\linewidth}{@{\extracolsep{\fill}}lcc@{}}
\toprule
\multicolumn{3}{@{}l}{\textbf{Power relative to redshifting alone}}\\
 & Initially stronger sector & Initially weaker sector\\[-1pt]
 & $B$ for $n>0$; $E$ for $n<0$ & $E$ for $n>0$; $B$ for $n<0$\\
\midrule
Subhorizon, oscillatory$^{b}$ & $\cos^2 x$ & $\mathcal R\sin^2 x$\\
Subhorizon, oscillation average & $1/2$ & $\mathcal R/2$\\
Superhorizon, $|n|>1/2$, $k\to0$ & $1$ & $\big[1+2(|n|-1/2)L\big]^2$\\
Superhorizon, $0<|n|<1/2$ & $1$ & $\mathcal R x^2$ if $\mathcal R x^2\gg1$;\quad $1$ as $k\to0$\\
\bottomrule
\end{tabular*}

\smallskip
\begin{minipage}{\linewidth}\raggedright
$^{b}$Each entry is the leading ratio $P_X(k,\eta_{\rm reh})/[(a_I/a_{\rm reh})^4P_X^{(I)}(k)]$ for that sector. Here $\mathcal R$ is the stronger-to-weaker inflationary power ratio, $x=k(\eta_{\rm reh}-\eta_I)=Ly$, $y=k/k_I$, $y_{\rm reh}=k_{\rm reh}/k_I$, and $L=2(y_{\rm reh}^{-1}-1)/(1+3w)$. The subhorizon entries assume $\mathcal R\gg1$ and do not resolve oscillation nodes. A power ratio is the \emph{square} of the corresponding field-strength ratio.
\end{minipage}

\bigskip
\begin{tabular*}{\linewidth}{@{\extracolsep{\fill}}lcc@{}}
\toprule
\multicolumn{3}{@{}l}{\textbf{Which couplings give flat or red spectra?}}\\
 & Scale invariant ($q=0$) & Red ($q<0$)\\
\midrule
Subhorizon envelope, either sector & $n=\pm2$ & $|n|>2$\\
Deep superhorizon, magnetic & $n=2$ or $-3$ & $n>2$ or $n<-3$\\
Deep superhorizon, electric & $n=-2$ or $3$ & $n<-2$ or $n>3$\\
\bottomrule
\end{tabular*}

\smallskip
\begin{minipage}{\linewidth}\raggedright
Other couplings in the stated open ranges give blue spectra ($q>0$) in the corresponding row. For example, $n=-2$ gives a flat magnetic envelope inside the horizon and a $k^2$ magnetic spectrum outside it. At $n=-3$ the magnetic envelope instead scales as $k^{-2}$ inside and is flat outside. The electric spectra at $n=+2,+3$ give the exchanged cases. See Figs.~\ref{fig:w0p1positiven}--\ref{fig:w1negativen}. The four open ranges exclude $n=0,\pm1/2$.
\end{minipage}
\end{table}

\section{Discussion and conclusion}
\label{sec:discussion}

In this work, we have studied how mode matching at the end of
inflation, together with a physically motivated interval of zero
conductivity preceding radiation domination, shapes the primordial
electromagnetic spectra generated by inflationary magnetogenesis. Using a
simple, analytically tractable Ratra-type model with non-conformal coupling
index $n$, we showed that matching the gauge-field mode function and its
first time derivative at the end of inflation -- rather than matching the
power spectra directly -- is essential for correctly capturing the
subsequent evolution of the magnetic and electric sectors. This full
mode-matching procedure reveals a phase-sensitive interference between the
two sectors that is otherwise entirely missed.

We derived exact mode-matched expressions for the magnetic and electric power spectra and obtained their analytic asymptotics on scales that are subhorizon and superhorizon at the end of reheating. The resulting evolution displays a clear electric-magnetic complementarity. For positive values of the non-conformal coupling index $n$, the magnetic spectrum generally preserves the tilt inherited from inflation, while the electric spectrum can be enhanced on modes that re-enter before reheating. For negative $n$, the roles of the two sectors are reversed: the electric spectrum retains its inflationary character, whereas magnetic power can be enhanced through the conversion of the initially dominant electric contribution. The numerical results confirm these asymptotic behaviors and display the turnover around the comoving reheating scale.

Our central result is that phase-sensitive mode matching redistributes power between the magnetic and electric sectors in the low-conductivity epoch. Without a conduction current, the physical electromagnetic energy density redshifts as $a^{-4}$, so $a^4\rho_{\rm EM}$ is conserved; this holds mode by mode for the sum of the two spectra, without oscillation averaging. For $k_{\rm reh}\ll k\ll k_I$, when one inflationary sector dominates, the weaker sector inherits its leading envelope slope. For modes still outside the horizon at reheating, the outer branches $|n|>1/2$ admit a scale-independent enhancement in the weaker sector. For $0<|n|<1/2$, the converted contribution has a different slope and need not dominate on the deepest superhorizon scales. Overall, our results underscore that predictions for present-day primordial magnetic fields cannot be reliably extracted from the inflationary spectrum alone\footnote{Even a pre-inflationary thermal history can lead to significant enhancement in present-day magnetic field amplitudes \cite{Berera:2026kmv}.}. The intervening thermal history of the universe, and in particular the finite time required to establish a conducting plasma after inflation, is an essential ingredient that must be incorporated for any quantitatively accurate late-time estimate. In other words, inflationary magnetogenesis and the post-inflationary thermal history cannot generally be treated as independent problems.

We then extended this analysis into the subsequent radiation-dominated era,
where a highly conducting plasma is established. Working directly at the
level of the mode functions, we showed explicitly how the electric spectrum
has a fast damped transient, while the magnetic spectrum can be treated as flux frozen under the conditions of Eq.~\eqref{eq:magnetic_flux_freezing}. In this limit and in the absence of significant subsequent plasma processing, the magnetic spectrum redshifts as radiation and retains the modifications imprinted during the conductivity gap. Using this result, we derived
an explicit expression for the enhancement of the late-time smoothed
magnetic field strength relative to a naive estimate that assumes only
$a^{-4}$ redshift dilution of the inflationary spectrum, and showed that this
enhancement can become substantial for a sufficiently long and appropriately
tilted post-inflationary epoch, particularly in the branch $n<-1/2$. However, a fully consistent scenario capable of realizing the large late-time field strengths suggested by our analysis would therefore need to pair the present post-inflationary treatment with an inflationary magnetogenesis mechanism in which electric backreaction is separately controlled.

Beyond its implications for late-time primordial magnetic field strength estimates, the framework developed here is more broadly applicable. The essential ingredients -- exact mode matching at the end of inflation, and a finite epoch of negligible conductivity preceding the conducting radiation era -- are not specific to the particular Ratra-type coupling used here and can be adapted to other magnetogenesis mechanisms and other assumptions about the microphysics of reheating. (The evolution of a generic inflationary electric and magnetic spectrum has been demonstrated in App~\ref{sec:appA}.) Moreover, since the redistribution of electromagnetic energy during this epoch depends sensitively on the post-inflationary equation of state and its duration, this mechanism opens the possibility of using observational constraints on late-time magnetic fields to constrain the physics of reheating itself, complementary to any stochastic gravitational-wave (GW) signatures that may arise from the same non-conformal dynamics. In particular, the $a^{-4}$ dilution of the total power during the gap follows from the restored, source-free Maxwell equations, independently of the mechanism that prepared the initial data. It need not hold in a model with a residual coupling or source during that interval.

Several generalizations merit further investigation. A microscopic treatment of charged-particle production, thermalization and induced currents~\cite{Mukaida:2015ria,Kobayashi:2014zza} would allow one to replace the idealized sudden transition to a conducting plasma with a continuous interpolation. It would also be interesting to apply the transfer formalism to helical and axion--gauge-field magnetogenesis scenarios~\cite{Garretson:1992vt,Durrer:2010mq,Caprini:2014mja}, and to curvature-coupled models~\cite{Turner:1987bw,Bamba:2006ga}. Finally, the interplay between the enhanced electromagnetic spectra found here, backreaction constraints, and GW production will be presented in the near future in a companion paper. Combining the phase-sensitive transfer relations derived here with observational constraints on primordial magnetic fields and with GW probes of reheating provides a promising route toward constraining this otherwise poorly known epoch.

\section*{Acknowledgments}
The authors acknowledge the use of generative AI for producing tables in the draft. 

AB acknowledges the Regional Passport Office (WB) and the Election
Commission of India. SB is supported in part by a start-up grant from the Indian Statistical Institute and by an Honorary Fellowship at the University of Edinburgh.

\appendix

\section{General phase-sensitive transfer relations for post-inflationary electromagnetic spectra}
\label{sec:appA}

The analysis in the main text used a non-conformally coupled Ratra-type model to specify the electromagnetic initial conditions at the end of inflation. The subsequent evolution through a low-conductivity epoch, however, admits a more general formulation. In this appendix, we derive the corresponding transfer relations without assuming a particular conformal-symmetry-breaking mechanism during inflation.

We make the following assumptions:
\begin{enumerate}
\item A massless $U(1)$ gauge field is present at the end
of inflation.
\item Standard Maxwell theory is restored immediately
afterwards.
\item The gauge-field mode function and its first derivative
are continuous across the transition at $\eta=\eta_I$. In the gauge-kinetic model this uses $f_I=1$.
\item Conduction and other sources of electric current are negligible throughout the interval to which the transfer equations are applied.
\end{enumerate}
In the per-polarization convention of Sec.~\ref{sec:inflationary_electrodynamics}, the inflationary magnetic and electric spectra on superhorizon scales are well-defined at $\eta=\eta_I$, and may be parametrized as
\begin{equation}
    P_B^{(I)}(k)=\dfrac{k^5}{2\pi^2a_I^4}|A_k(\eta_I)|^2=C_B\left(\dfrac{k}{k_I}\right)^{n_B}=C_By^{n_B}\:,
\end{equation}
and
\begin{equation}
    P_E^{(I)}(k)=\dfrac{k^3}{2\pi^2a_I^4}|A_k'(\eta_I)|^2=C_E\left(\dfrac{k}{k_I}\right)^{n_E}=C_Ey^{n_E}\:,
\end{equation}
where $k_I\equiv a_IH_I$ is the comoving scale associated with the end of
inflation, used as a ``pivot'' scale to normalize the scale-dependence and make the dimensions of the amplitudes $C_B$ and $C_E$ identical. The power-law parametrization is convenient but not required for the transfer relations. These amplitudes, together with the spectral indices $n_B$ and $n_E$, and the relative phase introduced below will be determined by the underlying magnetogenesis model.

During the subsequent low-conductivity epoch, the gauge-field mode obeys the
free Maxwell equation
\begin{equation}
    A_k''+k^2A_k=0.
    \label{eq:appendix_free_mode_equation}
\end{equation}
Imposing continuity of $A_k$ and $A_k'$ at $\eta_I$, the solution can be
written directly in terms of the inflationary initial data:
\begin{equation}
    A_k(\eta)=
    A_k(\eta_I)\cos[k(\eta-\eta_I)]
    +
    \frac{A_k'(\eta_I)}{k}
    \sin[k(\eta-\eta_I)]\:.
    \label{eq:appendix_mode_solution}
\end{equation}
Its first derivative is
\begin{equation}
    A_k'(\eta)=
    A_k'(\eta_I)\cos[k(\eta-\eta_I)]
    -
    kA_k(\eta_I)\sin[k(\eta-\eta_I)]\:.
    \label{eq:appendix_mode_derivative}
\end{equation}

Substitution into the definitions of the magnetic and electric power spectra
gives
\begin{eqnarray}
    P_B(k,\eta)=
    \left(\frac{a_I}{a(\eta)}\right)^4
    \frac{1}{2}
    \Bigg[
    &&
    P_B^{(I)}(k)
    \left\{1+\cos[2k(\eta-\eta_I)]\right\}
    \nonumber\\
    &&
    +P_E^{(I)}(k)
    \left\{1-\cos[2k(\eta-\eta_I)]\right\}
    \nonumber\\
    &&
    +2\sqrt{P_B^{(I)}(k)P_E^{(I)}(k)}
    \cos\Delta\phi_k\,
    \sin[2k(\eta-\eta_I)]
    \Bigg]\:,
    \label{eq:pbkgensol}
\end{eqnarray}
and
\begin{eqnarray}
    P_E(k,\eta)=
    \left(\frac{a_I}{a(\eta)}\right)^4
    \frac{1}{2}
    \Bigg[
    &&
    P_E^{(I)}(k)
    \left\{1+\cos[2k(\eta-\eta_I)]\right\}
    \nonumber\\
    &&
    +P_B^{(I)}(k)
    \left\{1-\cos[2k(\eta-\eta_I)]\right\}
    \nonumber\\
    &&
    -2\sqrt{P_B^{(I)}(k)P_E^{(I)}(k)}
    \cos\Delta\phi_k\,
    \sin[2k(\eta-\eta_I)]
    \Bigg]\:,
    \label{eq:pekgensol}
\end{eqnarray}
where
\begin{equation}
    \Delta\phi_k\equiv\phi_B(k)-\phi_E(k)
\end{equation}
is the relative phase between the complex quantities
$A_k(\eta_I)$ and $A_k'(\eta_I)$. Explicitly,
\begin{equation}
    \operatorname{Re}
    \left[
    A_k(\eta_I)A_k^{*\,\prime}(\eta_I)
    \right]
    =
    |A_k(\eta_I)|
    |A_k'(\eta_I)|
    \cos\Delta\phi_k\:.
    \label{eq:relative_phase_definition}
\end{equation}

Equations~\eqref{eq:pbkgensol} and~\eqref{eq:pekgensol} are the general
phase-sensitive transfer relations for a free electromagnetic field evolving
in a low-conductivity post-inflationary background. They show that the
magnetic and electric spectra at later times are not determined by the two
initial spectra alone. The relative phase is an additional piece of information that is lost if the transition is formulated purely at the level of power spectra.

For a specified magnetogenesis model, $\Delta\phi_k$ can be obtained from the
complex mode function. Writing
\begin{equation}
    A_k(\eta)=|A_k(\eta)|e^{if_k(\eta)},
\end{equation}
one finds
\begin{equation}
    |A_k'(\eta)|=
    \left[
    |A_k(\eta)|'^2+
    f_k'(\eta)^2|A_k(\eta)|^2
    \right]^{1/2}\:,
\end{equation}
and therefore
\begin{equation}
    \cos\Delta\phi_k=
    \frac{|A_k(\eta_I)|'}
    {\left[
    |A_k(\eta_I)|'^2+
    f_k'(\eta_I)^2|A_k(\eta_I)|^2
    \right]^{1/2}}\:.
    \label{eq:relative_phase_polar}
\end{equation}
The relative phase is consequently fixed once the inflationary mode function
and its derivative are known.

Finally, adding Eqs.~\eqref{eq:pbkgensol} and~\eqref{eq:pekgensol} yields
\begin{equation}
    P_B(k,\eta)+P_E(k,\eta)=
    \left(\frac{a_I}{a(\eta)}\right)^4
    \left[
    P_B^{(I)}(k)+P_E^{(I)}(k)
    \right].
    \label{eq:general_energy_transfer}
\end{equation}
Thus, the total electromagnetic spectrum redshifts exactly as radiation.
Mode matching does not create electromagnetic energy after inflation; rather,
it redistributes the initial energy between the magnetic and electric
components. This redistribution, and its dependence on the relative phase,
is the central physical effect captured by the mode-level matching procedure.

\bibliographystyle{JHEP}
\bibliography{main.bib}

\end{document}